\def\combinedpdf{}
\documentclass[%
    aps,
    prl,
    reprint,
    superscriptaddress,
    nolongbibliography,
    nobibnotes,
    nofootinbib,
    amsmath,
    amssymb,
]{revtex4-2}

\IfFileExists{preamble.tex}{
\usepackage{graphicx}
\usepackage{tabularx}
\usepackage{dcolumn}
\usepackage{bm}
\usepackage{bold-extra}
\usepackage[ruled,vlined]{algorithm2e}

\usepackage[dvipsnames]{xcolor}
\usepackage[hidelinks]{hyperref}
\usepackage{acronym}
\usepackage{physics}
\usepackage{orcidlink}
\usepackage{xspace}
\usepackage{datatool}

\usepackage{multirow}

\usepackage{titlesec}

\graphicspath{{plots}{plots/posterior_samples}{plots/prior_samples}}

\IfFileExists{acronyms.tex}{\newacro{PE}[PE]{parameter estimation}
\newacro{GW}[GW]{gravitational-wave}
\newacro{GWTC-5}[GWTC-5]{fifth gravitational-wave transient catalog}
\newacro{GWTC-4}[GWTC-4]{fourth gravitational-wave transient catalog}
\newacro{GWTC-3}[GWTC-3]{third gravitational-wave transient catalog}
\newacro{GWTC-2}[GWTC-2]{second gravitational-wave transient catalog}
\newacro{GWTC}[GWTC]{gravitational wave transient catalog}
\newacro{LVK}[LVK]{LIGO---Virgo---KAGRA collaborations}
\newacro{O4}[O4]{fourth observing run}
\newacro{O3}[O3]{third observing run}
\newacro{HMC}[HMC]{Hamiltonian Monte Carlo}
\newacro{MC}[MC]{Monte Carlo}
\newacro{NUTS}[NUTS]{No-U-Turn Sampler}
\newacro{IID}[IID]{identically and independently distributed}
\newacro{SFR}[SFR]{star formation rate}
\newacro{KDE}[KDE]{kernel density estimate}
\newacro{BBH}[BBH]{binary black-hole}
\newacro{BNS}[BNS]{binary neutron star}
\newacro{NSBH}[NSBH]{neutron star-black hole binary}
\newacro{NS}[NS]{neutron star}
\newacro{BH}[BH]{black hole}
\newacro{GR}[GR]{general relativity}
\newacro{2G1G}[2G+1G]{second generation, first generation merger}

\newacro{PISN}[PISN]{pair-instability supernova}
\newacro{PPISN}[PPISN]{pulsational pair-instability supernova}

\newacro{PPC}[PPC]{posterior predictive check}
\newacro{MI}[MI]{mutual information}
\newacro{CAR}[CAR]{conditional autoregressive}
\newacro{ICAR}[ICAR]{intrinsic conditional autoregressive}
\newacro{PDF}[PDF]{probability density function}
\newacro{KL}[KL]{Kullback--Leibler}
\newacro{JS}[JS]{Jensen--Shannon}

\newacro{XLA}[XLA]{Accelerated Linear Algebra}
\newacro{HLV}[HLV]{Hanford, Livingston and Virgo}
\newacro{FAR}[FAR]{false-alarm rate}
\newacro{SNR}[SNR]{signal-to-noise ratio}
\newacro{IID}[IID]{independent and identically distributed}
\newacro{PSD}[PSD]{power spectral density}
\newacro{DAG}[DAG]{directed acyclic graph}
\newacro{SM}[SM]{Supplemental Material}
\newacro{EM}[EM]{End Matter}

\newacro{CE}[CE]{common-envelope}
\newacro{OC}[OC]{open cluster}
\newacro{NSC}[NSC]{nuclear star cluster}
\newacro{CHE}[CHE]{chemically-homogeneous evolution}
\newacro{GC}[GC]{globular cluster}
\newacro{AGN}[AGN]{active galactic nuclei}
\newacro{SMT}[SMT]{stable mass transfer}

\newacro{MS}[MS]{main sequence}
\newacro{SN}[SN]{supernova}
\newacroplural{SN}[SNe]{supernovae}
\newacro{XRB}[XRB]{X-ray binary}
\newacroplural{XRB}[XRBs]{X-ray binaries}

\newacro{CAR}[CAR]{conditional auto-regressive}
\newacro{SPDE}[SPDE]{stochastic partial differential equation}
\newacro{GMRF}[GMRF]{Gaussian Markov random field}
}{}

\newcommand{\inputmacros}[1]{\IfFileExists{macros/#1.tex}{\input{macros/#1}}{\input{draft/macros/#1}}}

\newcommand{\jointTenMuFlex}{9.7^{+1.0}_{-0.5}}
\newcommand{\jointTenSigmaFlex}{0.9^{+0.5}_{-0.3}}

\newcommand{\jointTenQMeanFlex}{0.86^{+0.07}_{-0.16}}

\newcommand{\jointTenPeakFracFlex}{100}
\newcommand{\jointThirtyFiveMuFlex}{32.3^{+2.0}_{-2.9}}
\newcommand{\jointThirtyFiveSigmaFlex}{4.2^{+2.9}_{-1.7}}

\newcommand{\jointThirtyFiveQMeanFlex}{0.87^{+0.05}_{-0.07}}

\newcommand{\jointThirtyFivePeakFracFlex}{97.5}
\newcommand{\jointTwentyMuFlex}{20.8^{+2.2}_{-2.3}}
\newcommand{\jointTwentySigmaFlex}{2.5^{+1.7}_{-1.2}}

\newcommand{\jointTwentyQMeanFlex}{0.48^{+0.11}_{-0.13}}

\newcommand{\jointTwentyPeakFracFlex}{98.9}
\newcommand{\jointSixtyMuFlex}{59.4^{+8.9}_{-12.2}}
\newcommand{\jointSixtySigmaFlex}{7.4^{+8.6}_{-4.0}}

\newcommand{\jointSixtyQMeanFlex}{0.54^{+0.15}_{-0.25}}

\newcommand{\jointSixtyPeakFracFlex}{92.8}
\newcommand{\jointTenMuGauss}{9.5^{+0.9}_{-0.5}}
\newcommand{\jointTenSigmaGauss}{0.9^{+0.5}_{-0.3}}

\newcommand{\jointThirtyFiveMuGauss}{32.1^{+1.9}_{-2.6}}
\newcommand{\jointThirtyFiveSigmaGauss}{4.2^{+2.8}_{-1.7}}

\newcommand{\jointTwentyMuGauss}{20.7^{+2.6}_{-2.7}}
\newcommand{\jointTwentySigmaGauss}{2.5^{+2.1}_{-1.1}}

\newcommand{\jointSixtyMuGauss}{58.6^{+8.2}_{-12.7}}
\newcommand{\jointSixtySigmaGauss}{7.8^{+8.6}_{-4.2}}

\newcommand{\pairTenTwentyMRemMeanFlex}{17.2^{+0.6}_{-0.8}}

\newcommand{\pairTenTwentyHiAboveRemnantFlex}{98.6}

\newcommand{\pairThirtyFiveSixtyMRemMeanFlex}{57.6^{+3.6}_{-6.6}}

\newcommand{\pairThirtyFiveSixtyHiAboveRemnantFlex}{64}

\newcommand{\peakTenExcessPLocFlex}{99.2}

\newcommand{\peakTenExcessLocFlex}{9.5^{+0.8}_{-0.8}}
\newcommand{\peakTenExcessIntFlex}{2.9^{+2.0}_{-1.7}}

\newcommand{\peakTenExcessPLocPriorFlex}{47}
\newcommand{\peakTenExcessOddsFlex}{130}
\newcommand{\peakTenExcessIntPriorFlex}{-0.1^{+3.2}_{-2.8}}

\newcommand{\peakThirtyFiveExcessPLocFlex}{99.4}

\newcommand{\peakThirtyFiveExcessLocFlex}{33.6^{+1.4}_{-4.0}}
\newcommand{\peakThirtyFiveExcessIntFlex}{0.33^{+0.26}_{-0.22}}

\newcommand{\peakThirtyFiveExcessPLocPriorFlex}{51}
\newcommand{\peakThirtyFiveExcessOddsFlex}{160}
\newcommand{\peakThirtyFiveExcessIntPriorFlex}{0.01^{+0.72}_{-0.69}}

\newcommand{\peakThirtyFiveExcessPLocAllQFlex}{92.8}

\newcommand{\peakThirtyFiveExcessAllQOddsFlex}{12}

\newcommand{\peakTwentyExcessPLocFlex}{99.8}

\newcommand{\peakTwentyExcessLocFlex}{21.1^{+2.8}_{-1.7}}
\newcommand{\peakTwentyExcessIntFlex}{0.91^{+0.70}_{-0.55}}

\newcommand{\peakTwentyExcessPLocPriorFlex}{52}
\newcommand{\peakTwentyExcessOddsFlex}{460}
\newcommand{\peakTwentyExcessIntPriorFlex}{0.0^{+1.1}_{-1.1}}

\newcommand{\peakSixtyExcessPLocFlex}{96.2}

\newcommand{\peakSixtyExcessLocFlex}{60.4^{+11.1}_{-7.2}}
\newcommand{\peakSixtyExcessIntFlex}{0.90^{+0.87}_{-0.84}}

\newcommand{\peakSixtyExcessPLocPriorFlex}{48}
\newcommand{\peakSixtyExcessOddsFlex}{28}
\newcommand{\peakSixtyExcessIntPriorFlex}{0.0^{+1.7}_{-1.6}}

\newcommand{\mOnePctNinetyNineAllFlex}{53^{+39}_{-12}}
\newcommand{\mOnePctNinetyNineNineAllFlex}{96^{+95}_{-27}}
\newcommand{\mOnePctNinetyNineHiFlex}{38.6^{+7.4}_{-2.5}}
\newcommand{\mOnePctNinetyNineNineHiFlex}{56^{+103}_{-13}}
\newcommand{\mOnePctNinetyNineLoFlex}{66^{+24}_{-13}}
\newcommand{\mOnePctNinetyNineNineLoFlex}{105^{+82}_{-33}}
\newcommand{\mOnePctNinetyNineAllGauss}{51^{+13}_{-10}}

\newcommand{\mOnePctNinetyNineHiGauss}{38.0^{+3.8}_{-2.1}}

\newcommand{\mOnePctNinetyNineLoGauss}{67^{+17}_{-12}}

\newcommand{\qWindowTenFlex}{0.85^{+0.07}_{-0.14}}
\newcommand{\qWindowTwentyFlex}{0.54^{+0.09}_{-0.10}}
\newcommand{\qWindowThirtyFiveFlex}{0.83^{+0.06}_{-0.12}}
\newcommand{\qWindowSixtyFlex}{0.57^{+0.13}_{-0.16}}
\newcommand{\qModeWindowTenFlex}{0.94^{+0.06}_{-0.24}}
\newcommand{\qModeWindowTwentyFlex}{0.49^{+0.20}_{-0.29}}
\newcommand{\qModeWindowThirtyFiveFlex}{0.96^{+0.04}_{-0.16}}
\newcommand{\qModeWindowSixtyFlex}{0.57^{+0.20}_{-0.50}}
\newcommand{\qContrastTenTwentyMedFlex}{0.31^{+0.12}_{-0.17}}
\newcommand{\qContrastTenTwentyPFlex}{99.8}

\newcommand{\qContrastTenTwentyPPriorFlex}{63}

\newcommand{\qContrastTenTwentyBFFlex}{290}
\newcommand{\qContrastThirtyFiveTwentyMedFlex}{0.29^{+0.11}_{-0.15}}
\newcommand{\qContrastThirtyFiveTwentyPFlex}{99.5}

\newcommand{\qContrastThirtyFiveTwentyPPriorFlex}{45}

\newcommand{\qContrastThirtyFiveTwentyBFFlex}{220}
\newcommand{\qContrastThirtyFiveSixtyMedFlex}{0.25^{+0.16}_{-0.16}}
\newcommand{\qContrastThirtyFiveSixtyPFlex}{99.0}

\newcommand{\qContrastThirtyFiveSixtyPPriorFlex}{56}

\newcommand{\qContrastThirtyFiveSixtyBFFlex}{75}
\newcommand{\qWindowTenGauss}{0.88^{+0.05}_{-0.13}}
\newcommand{\qWindowTwentyGauss}{0.54^{+0.10}_{-0.09}}
\newcommand{\qWindowThirtyFiveGauss}{0.83^{+0.05}_{-0.11}}
\newcommand{\qWindowSixtyGauss}{0.58^{+0.10}_{-0.14}}
\newcommand{\qModeWindowTenGauss}{0.96^{+0.03}_{-0.23}}
\newcommand{\qModeWindowTwentyGauss}{0.51^{+0.27}_{-0.24}}
\newcommand{\qModeWindowThirtyFiveGauss}{0.97^{+0.02}_{-0.15}}
\newcommand{\qModeWindowSixtyGauss}{0.57^{+0.18}_{-0.45}}
\newcommand{\qContrastTenTwentyMedGauss}{0.33^{+0.11}_{-0.15}}
\newcommand{\qContrastTenTwentyPGauss}{> 99.95}

\newcommand{\qContrastTenTwentyPPriorGauss}{63}

\newcommand{\qContrastTenTwentyBFGauss}{> 1200}
\newcommand{\qContrastThirtyFiveTwentyMedGauss}{0.28^{+0.11}_{-0.15}}
\newcommand{\qContrastThirtyFiveTwentyPGauss}{99.7}

\newcommand{\qContrastThirtyFiveTwentyPPriorGauss}{46}

\newcommand{\qContrastThirtyFiveTwentyBFGauss}{400}
\newcommand{\qContrastThirtyFiveSixtyMedGauss}{0.24^{+0.15}_{-0.14}}
\newcommand{\qContrastThirtyFiveSixtyPGauss}{99.7}

\newcommand{\qContrastThirtyFiveSixtyPPriorGauss}{55}

\newcommand{\qContrastThirtyFiveSixtyBFGauss}{270}

\newcommand{\peakOddsGapAllPFlex}{2.1}
\newcommand{\peakOddsGapAllPPriorFlex}{25}
\newcommand{\peakOddsGapAllBFFlex}{0.067}

\newcommand{\peakOddsGapAllRatioLoFlex}{0.44^{+0.40}_{-0.21}}
\newcommand{\peakOddsGapAllRatioHiFlex}{6.7^{+8.6}_{-3.5}}
\newcommand{\peakOddsGapHiPFlex}{97.5}
\newcommand{\peakOddsGapHiPPriorFlex}{26}
\newcommand{\peakOddsGapHiBFFlex}{110}

\newcommand{\peakOddsGapHiRatioLoFlex}{2.7^{+8.6}_{-1.5}}
\newcommand{\peakOddsGapHiRatioHiFlex}{9.2^{+15.1}_{-5.0}}
\newcommand{\peakOddsFeatTenPFlex}{98.6}
\newcommand{\peakOddsFeatTenPPriorFlex}{23}
\newcommand{\peakOddsFeatTenBFFlex}{240}

\newcommand{\peakOddsFeatTwentyPFlex}{92.8}
\newcommand{\peakOddsFeatTwentyPPriorFlex}{24}
\newcommand{\peakOddsFeatTwentyBFFlex}{40}

\newcommand{\peakOddsFeatThirtyFivePFlex}{97.5}
\newcommand{\peakOddsFeatThirtyFivePPriorFlex}{26}
\newcommand{\peakOddsFeatThirtyFiveBFFlex}{110}

\newcommand{\peakOddsFeatSixtyPFlex}{74}
\newcommand{\peakOddsFeatSixtyPPriorFlex}{24}
\newcommand{\peakOddsFeatSixtyBFFlex}{8.9}

\newcommand{\peakOddsGapAllPGauss}{2.5}
\newcommand{\peakOddsGapAllPPriorGauss}{24}
\newcommand{\peakOddsGapAllBFGauss}{0.084}

\newcommand{\peakOddsGapAllRatioLoGauss}{0.45^{+0.44}_{-0.20}}
\newcommand{\peakOddsGapAllRatioHiGauss}{6.6^{+7.6}_{-3.3}}
\newcommand{\peakOddsGapHiPGauss}{97.2}
\newcommand{\peakOddsGapHiPPriorGauss}{25}
\newcommand{\peakOddsGapHiBFGauss}{100}

\newcommand{\peakOddsGapHiRatioLoGauss}{2.6^{+8.2}_{-1.5}}
\newcommand{\peakOddsGapHiRatioHiGauss}{10^{+17}_{-6}}

\newcommand{\peakOddsFeatTenBFGauss}{420}

\newcommand{\peakOddsFeatTwentyBFGauss}{31}

\newcommand{\peakOddsFeatThirtyFiveBFGauss}{100}

\newcommand{\peakOddsFeatSixtyBFGauss}{5.8}

\newcommand{\chiQBroadSdQLoCoreFlex}{0.26^{+0.12}_{-0.09}}
\newcommand{\chiQBroadSdQHiCoreFlex}{0.08^{+0.05}_{-0.02}}

\newcommand{\chiQBroadProbCoreFlex}{99.6}
\newcommand{\chiQBroadProbPriorCoreFlex}{55}

\newcommand{\chiQBroadSdQLoCoreGauss}{0.25^{+0.13}_{-0.11}}
\newcommand{\chiQBroadSdQHiCoreGauss}{0.06^{+0.04}_{-0.02}}

\newcommand{\chiQBroadProbCoreGauss}{99.6}

\newcommand{\peakSpinTenPMeanFlex}{0.21^{+0.07}_{-0.06}}
\newcommand{\peakSpinTenPSdFlex}{0.09^{+0.06}_{-0.03}}
\newcommand{\peakSpinTenEffMeanCoreFlex}{0.04^{+0.03}_{-0.02}}
\newcommand{\peakSpinTenEffSdCoreFlex}{0.07^{+0.05}_{-0.02}}
\newcommand{\peakSpinTenPEffPosFlex}{99}

\newcommand{\peakSpinThirtyFivePMeanFlex}{0.29^{+0.07}_{-0.07}}
\newcommand{\peakSpinThirtyFivePSdFlex}{0.12^{+0.05}_{-0.04}}
\newcommand{\peakSpinThirtyFiveEffMeanCoreFlex}{0.02^{+0.03}_{-0.03}}
\newcommand{\peakSpinThirtyFiveEffSdCoreFlex}{0.10^{+0.04}_{-0.03}}
\newcommand{\peakSpinThirtyFivePEffPosFlex}{86}

\newcommand{\peakSpinTwentyPMeanFlex}{0.31^{+0.11}_{-0.09}}
\newcommand{\peakSpinTwentyPSdFlex}{0.17^{+0.08}_{-0.05}}
\newcommand{\peakSpinTwentyEffMeanCoreFlex}{0.03^{+0.08}_{-0.09}}
\newcommand{\peakSpinTwentyEffSdCoreFlex}{0.21^{+0.08}_{-0.06}}
\newcommand{\peakSpinTwentyPEffPosFlex}{74}

\newcommand{\peakSpinTwentyPMeanPriorFlex}{0.38^{+0.44}_{-0.30}}

\newcommand{\peakSpinSixtyPMeanFlex}{0.42^{+0.14}_{-0.13}}
\newcommand{\peakSpinSixtyPSdFlex}{0.18^{+0.08}_{-0.08}}
\newcommand{\peakSpinSixtyEffMeanCoreFlex}{-0.01^{+0.12}_{-0.13}}
\newcommand{\peakSpinSixtyEffSdCoreFlex}{0.24^{+0.09}_{-0.08}}
\newcommand{\peakSpinSixtyPEffPosFlex}{44}

\newcommand{\peakSpinTenPMeanGauss}{0.26^{+0.08}_{-0.08}}
\newcommand{\peakSpinTenPSdGauss}{0.12^{+0.05}_{-0.05}}
\newcommand{\peakSpinTenEffMeanCoreGauss}{0.04^{+0.02}_{-0.02}}
\newcommand{\peakSpinTenEffSdCoreGauss}{0.06^{+0.02}_{-0.02}}
\newcommand{\peakSpinTenPEffPosGauss}{99}

\newcommand{\peakSpinThirtyFivePMeanGauss}{0.31^{+0.07}_{-0.06}}
\newcommand{\peakSpinThirtyFivePSdGauss}{0.14^{+0.06}_{-0.04}}
\newcommand{\peakSpinThirtyFiveEffMeanCoreGauss}{0.02^{+0.02}_{-0.02}}
\newcommand{\peakSpinThirtyFiveEffSdCoreGauss}{0.08^{+0.03}_{-0.02}}
\newcommand{\peakSpinThirtyFivePEffPosGauss}{92}

\newcommand{\peakSpinTwentyPMeanGauss}{0.30^{+0.08}_{-0.08}}
\newcommand{\peakSpinTwentyPSdGauss}{0.13^{+0.06}_{-0.05}}
\newcommand{\peakSpinTwentyEffMeanCoreGauss}{0.03^{+0.03}_{-0.03}}
\newcommand{\peakSpinTwentyEffSdCoreGauss}{0.22^{+0.08}_{-0.06}}
\newcommand{\peakSpinTwentyPEffPosGauss}{94}

\newcommand{\peakSpinSixtyPMeanGauss}{0.34^{+0.16}_{-0.08}}
\newcommand{\peakSpinSixtyPSdGauss}{0.14^{+0.08}_{-0.05}}
\newcommand{\peakSpinSixtyEffMeanCoreGauss}{0.03^{+0.03}_{-0.04}}
\newcommand{\peakSpinSixtyEffSdCoreGauss}{0.24^{+0.09}_{-0.08}}
\newcommand{\peakSpinSixtyPEffPosGauss}{90}

\newcommand{\spinJumpPFlex}{30}

\newcommand{\rwTenNRwFlex}{49^{+2}_{-3}}

\newcommand{\rwTenNHalfRwFlex}{50^{+3}_{-1}}
\newcommand{\rwTenNPe}{29}

\newcommand{\rwTenNHalfPe}{32}
\newcommand{\rwThirtyFiveNRwFlex}{109^{+9}_{-9}}

\newcommand{\rwThirtyFiveNHalfRwFlex}{118^{+11}_{-10}}
\newcommand{\rwThirtyFiveNPe}{75}

\newcommand{\rwThirtyFiveNHalfPe}{77}
\newcommand{\rwTwentyNRwFlex}{34^{+5}_{-5}}

\newcommand{\rwTwentyNHalfRwFlex}{34^{+3}_{-5}}
\newcommand{\rwTwentyNPe}{32}

\newcommand{\rwTwentyNHalfPe}{28}
\newcommand{\rwSixtyNRwFlex}{31^{+6}_{-5}}

\newcommand{\rwSixtyNHalfRwFlex}{29^{+4}_{-5}}
\newcommand{\rwSixtyNPe}{57}

\newcommand{\rwSixtyNHalfPe}{56}
\newcommand{\rwTenNRwGauss}{49^{+2}_{-2}}

\newcommand{\rwTenNHalfRwGauss}{49^{+3}_{-0}}
\newcommand{\rwThirtyFiveNRwGauss}{108^{+9}_{-9}}

\newcommand{\rwThirtyFiveNHalfRwGauss}{117^{+11}_{-10}}
\newcommand{\rwTwentyNRwGauss}{34^{+6}_{-6}}

\newcommand{\rwTwentyNHalfRwGauss}{34^{+4}_{-5}}
\newcommand{\rwSixtyNRwGauss}{31^{+6}_{-5}}

\newcommand{\rwSixtyNHalfRwGauss}{29^{+4}_{-4}}

\newcommand{\mcPrecisionFlex}{1.9}

\newcommand{\mcMaxMapFlex}{0.46}

\newcommand{\mcPrecisionGauss}{1.7}

\newcommand{\mcMaxMapGauss}{0.40}

\newcommand{\cutBaseVarFlex}{4.3^{+2.2}_{-1.3}}
\newcommand{\cutBaseLnLFlex}{-7295^{+11}_{-12}}
\newcommand{\cutBaseSdQLoFlex}{0.26^{+0.12}_{-0.09}}
\newcommand{\cutBaseSdQHiFlex}{0.08^{+0.05}_{-0.02}}

\newcommand{\cutVarOneLnLFlex}{-7320^{+9}_{-10}}
\newcommand{\cutVarOneSdQLoFlex}{0.23^{+0.10}_{-0.07}}
\newcommand{\cutVarOneSdQHiFlex}{0.09^{+0.03}_{-0.02}}
\newcommand{\cutVarOneProbFlex}{100}

\newcommand{\cutNeffFiftySdQLoFlex}{0.26^{+0.13}_{-0.09}}
\newcommand{\cutNeffFiftySdQHiFlex}{0.08^{+0.06}_{-0.02}}

\newcommand{\cutNeffThirtyVarFlex}{8.8^{+5.6}_{-3.1}}

\newcommand{\cutNeffThirtySdQLoFlex}{0.27^{+0.13}_{-0.09}}
\newcommand{\cutNeffThirtySdQHiFlex}{0.08^{+0.07}_{-0.02}}

\newcommand{\cutBaseVarGauss}{3.9^{+2.1}_{-1.3}}

\newcommand{\cutBaseSdQLoGauss}{0.25^{+0.13}_{-0.11}}
\newcommand{\cutBaseSdQHiGauss}{0.06^{+0.04}_{-0.02}}

\newcommand{\cutVarOneProbGauss}{100}

\newcommand{\cutNeffFiftySdQLoGauss}{0.25^{+0.14}_{-0.12}}
\newcommand{\cutNeffFiftySdQHiGauss}{0.06^{+0.05}_{-0.02}}

\newcommand{\convLambRhatFlex}{1.002}
\newcommand{\convLambEssFlex}{1620}
\newcommand{\convAmpRhatFlex}{1.001}
\newcommand{\convAmpEssFlex}{902}
\newcommand{\convNuRhatFlex}{1.003}
\newcommand{\convNuEssFlex}{1184}
\newcommand{\convRangeRhatFlex}{1.003}
\newcommand{\convRangeEssFlex}{848}
\newcommand{\convLnLRhatFlex}{1.000}
\newcommand{\convLnLEssFlex}{1139}
\newcommand{\convPeakTenRhatFlex}{1.003}
\newcommand{\convPeakTenEssFlex}{522}
\newcommand{\convPeakTenSystFlex}{0.44}
\newcommand{\convPeakTwentyRhatFlex}{1.001}
\newcommand{\convPeakTwentyEssFlex}{1700}
\newcommand{\convPeakTwentySystFlex}{0.07}
\newcommand{\convPeakThirtyFiveRhatFlex}{1.000}
\newcommand{\convPeakThirtyFiveEssFlex}{1699}
\newcommand{\convPeakThirtyFiveSystFlex}{0.10}
\newcommand{\convPeakSixtyRhatFlex}{1.000}
\newcommand{\convPeakSixtyEssFlex}{1556}
\newcommand{\convPeakSixtySystFlex}{0.06}
\newcommand{\convSdQLoRhatFlex}{1.000}
\newcommand{\convSdQLoEssFlex}{1558}
\newcommand{\convSdQLoSystFlex}{0.05}
\newcommand{\convSdQHiRhatFlex}{1.002}
\newcommand{\convSdQHiEssFlex}{1224}
\newcommand{\convSdQHiSystFlex}{0.11}
\newcommand{\convLambRhatGauss}{1.001}
\newcommand{\convLambEssGauss}{1853}
\newcommand{\convAmpRhatGauss}{1.000}
\newcommand{\convAmpEssGauss}{1069}
\newcommand{\convNuRhatGauss}{1.002}
\newcommand{\convNuEssGauss}{1406}
\newcommand{\convRangeRhatGauss}{1.001}
\newcommand{\convRangeEssGauss}{1032}
\newcommand{\convLnLRhatGauss}{1.000}
\newcommand{\convLnLEssGauss}{802}
\newcommand{\convPeakTenRhatGauss}{0.999}
\newcommand{\convPeakTenEssGauss}{583}
\newcommand{\convPeakTenSystGauss}{0.37}
\newcommand{\convPeakTwentyRhatGauss}{1.000}
\newcommand{\convPeakTwentyEssGauss}{1810}
\newcommand{\convPeakTwentySystGauss}{0.07}
\newcommand{\convPeakThirtyFiveRhatGauss}{0.999}
\newcommand{\convPeakThirtyFiveEssGauss}{1676}
\newcommand{\convPeakThirtyFiveSystGauss}{0.09}
\newcommand{\convPeakSixtyRhatGauss}{1.000}
\newcommand{\convPeakSixtyEssGauss}{1438}
\newcommand{\convPeakSixtySystGauss}{0.05}
\newcommand{\convSdQLoRhatGauss}{1.000}
\newcommand{\convSdQLoEssGauss}{1320}
\newcommand{\convSdQLoSystGauss}{0.06}
\newcommand{\convSdQHiRhatGauss}{0.999}
\newcommand{\convSdQHiEssGauss}{1479}
\newcommand{\convSdQHiSystGauss}{0.15}

\newcommand{\Msun}{\ensuremath{M_{\odot}}}
\newcommand{\chieff}{\ensuremath{\chi_{\mathrm{eff}}}}
\newcommand{\chip}{\ensuremath{\chi_{\mathrm{p}}}}
\newcommand{\twoGoneG}{\ac{2G1G}\xspace}

\newcommand{\peryear}{\ensuremath{\,\mathrm{yr}^{-1}}}

\newcommand{\comment}[1]{}

\newcommand{\PixelPop}{\textsc{PixelPop}\xspace}

\newcommand{\flexiblespins}{\textsc{Flexible}\xspace}
\newcommand{\gaussianspins}{\textsc{Gaussian}\xspace}

\newcommand{\featTen}{10}
\newcommand{\featTwenty}{21}
\newcommand{\featThirtyFive}{32}  %
\newcommand{\featSixty}{59}

\newcommand{\LSE}{\operatorname{LSE}}

\newcolumntype{V}{@{\hspace{\tabcolsep}}>{\vline}c@{\hspace{\tabcolsep}}}  %

\newcommand{\papertitle}{
Equal and unequal-mass subpopulations of binary black holes with distinct spins
}

\newcommand{\paperauthors}{%
\author{Jack Heinzel\,\orcidlink{0000-0002-5794-821X}}
\affiliation{Center for Computational Astrophysics, Flatiron Institute, 162 5th Ave, New York, NY
10010}
\email{jheinzel@flatironinstitute.org}

\author{Matthew Mould\,\orcidlink{0000-0001-5460-2910}}
\affiliation{Nottingham Centre of Gravity \& School of Mathematical Sciences,\\University of Nottingham, University Park, Nottingham, NG7 2RD, United Kingdom}

}
}{}

\begin{document}

\IfFileExists{letter.tex}{\ifdefined\combinedpdf\else  %
\documentclass[%
    aps,
    prl,
    reprint,
    superscriptaddress,
    nolongbibliography,
    nobibnotes,
    nofootinbib,
    amsmath,
    amssymb,
]{revtex4-2}

\IfFileExists{preamble.tex}{}{}

\begin{document}

\fi

\titleformat{\section}[runin]{\itshape}{}{0pt}{}[---]
\titlespacing{\section}{\parindent}{\parskip}{0pt}
\titleformat{\subsection}[runin]{}{}{0pt}{}[:]
\titlespacing{\subsection}{\parindent}{\parskip}{1ex}

\title{\papertitle}
\paperauthors

\date{\today}

\begin{abstract}
The astrophysical processes leading to binary black-hole mergers imprint features in the underlying joint distribution of source properties that are measurable with gravitational waves, such as masses and spins. Uncovering these features requires flexible multidimensional population models. To this end, we introduce an improved version of the nonparametric model \PixelPop and use GWTC-5 to infer the four-dimensional population of masses, mass ratios, and effective aligned and precessing spins in high resolution. Near equal masses, the mass spectrum peaks at $\sim\featTen\,\Msun$ and $\sim\featThirtyFive\,\Msun$, with narrow effective-spin distributions and preferential spin alignment at $\sim \featTen\,\Msun$ but consistency with isotropic spins at $\sim\featThirtyFive\,\Msun$. For mass ratios $q \sim 0.5$, we observe primary-mass features at $\sim\featTwenty\,\Msun$ and $\sim\featSixty\,\Msun$ with wider spin distributions, broadly consistent with the products of repeated black-hole mergers. However, the $\sim\featTwenty\,\Msun$ sources are in slight tension with this interpretation, as their primary black holes are typically heavier and their precessing spins typically smaller than expected from the merger remnants of $\sim\featTen\,\Msun$ sources.
\end{abstract}

\maketitle

\section{Introduction}

With more than 250 \ac{BBH} mergers now cataloged by the LIGO~\cite{LIGOScientific:2014pky}, Virgo~\cite{VIRGO:2014yos}, and KAGRA~\cite{KAGRA:2020tym} (LVK)\acused{LVK} \ac{GW} detectors~\cite{LIGOScientific:2018mvr, LIGOScientific:2020ibl, LIGOScientific:2021usb, KAGRA:2021vkt, LIGOScientific:2025slb, LIGOScientific:2026wfs}, structures in their underlying population are emerging. The distribution of \ac{BH} masses has a prominent peak at $\sim 10\,\Msun$~\cite{LIGOScientific:2020kqk, Tiwari:2020otp, Edelman:2021zkw, KAGRA:2021duu, Callister:2023tgi, LIGOScientific:2025pvj, LIGOScientific:2026ctl}, a feature at $\sim 30$--$35 \Msun$ that may be a local peak or steepening~\cite{Talbot:2018cva, LIGOScientific:2020kqk, KAGRA:2021duu, Farah:2023vsc, LIGOScientific:2025pvj, LIGOScientific:2026ctl}, and a tail that extends into the theorized \ac{PISN} mass gap~\cite{Barkat:1967zz, Woosley:2016hmi, Fishbach:2017zga, Talbot:2018cva, Fishbach:2019ckx, Wang:2021mdt, Baxter:2021swn, Edelman:2021zkw, Golomb:2023vxm, Tong:2025wpz, Antonini:2025ilj, Ray:2025xti, Mould:2026sww}. Most \ac{BH} spins are small~\cite{Miller:2020zox, Roulet:2021hcu, Callister:2022qwb, Mould:2022xeu, Tong:2022iws, KAGRA:2021duu}, though there exists a subpopulation of rapid spins~\cite{Galaudage:2021rkt, Mould:2022ccw, Li:2023yyt, Antonini:2024het, Pierra:2024fbl, Hussain:2024qzl, Plunkett:2026pxt, Li:2025iux, Mould:2026hfh, LIGOScientific:2026ctl}. Overall, the astrophysical \ac{BBH} merger rate increases with redshift~\cite{Fishbach:2018edt, LIGOScientific:2020kqk, KAGRA:2021duu, LIGOScientific:2026ctl}. The distribution of source parameters is correlated as well: the spread of effective aligned spins \cite{Racine:2008qv, LIGOScientific:2026sit} appears to broaden with mass ratio~\cite{Callister:2021fpo, Adamcewicz:2022hce, Heinzel:2023hlb, LIGOScientific:2026ctl} and redshift~\cite{Biscoveanu:2022qac, Heinzel:2023hlb}, and appears to have a nonmonotonic structure across the mass distribution~\cite{Mould:2022ccw, Antonini:2025ilj, Tong:2025xir, Plunkett:2026pxt, Flanagan:2026ayy, Alvarez-Lopez:2026ymo, Rinaldi:2026nyb}.

The astrophysical origin of these features is not settled. \acp{BBH} may form from isolated stellar systems~\cite{Belczynski:2016obo, Stevenson:2017tfq, vanSon:2022myr, Silsbee:2016djf, Antonini:2017ash}), through encounters in dense star clusters~\cite{Rodriguez:2016vmx, Antonini:2022vib}, or from alternative channels, each leaving different fingerprints on the population. For example, isolated binaries tend to have spins aligned with the orbital angular momentum, while dynamically assembled binaries have isotropically oriented spins~\cite{Mandel:2009nx, Rodriguez:2016vmx, Farr:2017uvj}, though even these may not be concrete predictions~\cite{Kalogera:1999tq, Gerosa:2018wbw, Steinle:2020xej, Baibhav:2024rkn, Martinez:2026xiq, Dossena:2026cwf}. In dense environments, the second-generation (2G) remnant from the previous merger of two first-generation (1G) \acp{BH} can merge again, leading to a 2G+1G merger where the more massive component has roughly twice the mass of its companion and a spin magnitude near 0.7~\cite{Gerosa:2017kvu, Fishbach:2017dwv, Gerosa:2021mno}.

These scenarios may best be distinguished by the multidimensional features they imprint on the population of masses and spins. Previous high-dimensional (e.g., three or four) analyses have relied on strong physics-motivated models \cite{Zevin:2020gbd, Wong:2020ise, Bouffanais:2021wcr, Mould:2022ccw, Colloms:2025hib, Plunkett:2026pxt}, agnostic \cite{Tiwari:2020vym, Rinaldi:2021bhm, Toubiana:2025syw, Cheng:2026bpc, DeRenzis:2026hcp} and informed \cite{Godfrey:2023oxb, Banagiri:2025dmy, Berti:2025usa, Ray:2026uur, Galaudage:2026opk, Padhyegurjar:2026scg, Padhyegurjar:2026slt, Guttman:2026cnv, Zeeshan:2026mpr} mixture models, and kernel density estimates \cite{Sadiq:2025aog, Sadiq:2025vly}, and recent work has pushed coarse-grained nonparametric models to this dimensionality \cite{Alvarez-Lopez:2025ltt, Sridhar:2025kvi, Ray:2026qer} too.
Here, we jointly fit the population of \ac{BBH} masses, mass ratios, and two effective spins from the \ac{GW} observations of the \ac{LVK}. We employ an upgraded version of the nonparametric \PixelPop population model \cite{Heinzel:2024jlc, Heinzel:2024hva, Alvarez-Lopez:2025ltt}, letting each distribution correlate flexibly and providing a high-resolution view of the four-dimensional source population.

Our analysis reveals four clear features: primary mass peaks $\sim\featTen\,\Msun$ and $\sim\featThirtyFive\,\Msun$ concentrated towards equal mass ratios and small spin magnitudes, the former (latter) with preferentially aligned (isotropic) spin orientations; two further features at $\sim\featTwenty,\featSixty\,\Msun$ with unequal mass ratios and broader effective spin distributions, indicative of rapid spins and isotropic orientations. These four features explain previously inferred correlations between masses and spins \cite{Callister:2024cdx}.

The $\sim\featTen, \,\featThirtyFive\,\Msun$ features may be interpreted as 1G+1G subpopulations, and the $\sim\featTwenty,\,\featSixty\,\Msun$ features as 2G+1G subpopulations, in line with previous evidence for hierarchical mergers~\cite{Kimball:2020qyd, Mould:2022ccw, Wang:2022gnx, Li:2023yyt, Plunkett:2026pxt, Vijaykumar:2026zjy, Farah:2026jlc} and repeated mass scales~\cite{Tiwari:2020otp, Tiwari:2025oah, Li:2026iae, Mould:2026hfh}. The $\sim\featSixty\,\Msun$ feature passes a number of consistency tests we consider for the 2G+1G hypothesis. Its effective-spin distributions match 2G+1G expectations and its primary masses match the remnants of mergers between two $\sim\featThirtyFive\,\Msun$ BHs. The $\sim\featTwenty\,\Msun$ feature fits less cleanly: its primaries are heavier than remnants of mergers between $\sim\featTen\,\Msun$ BHs and its precessing spins are smaller than expected if each primary carried a remnant spin $\sim0.7$ with isotropic orientations. These binaries may instead involve other progenitors or even higher-generation mergers~\cite{Tiwari:2026bvx}, or form through a different channel entirely.

\section{Methods}

We infer the population of \ac{BBH} mergers using the 259 \ac{GW} events with \acp{FAR} $<1\peryear$ from \ac{GWTC-5} \cite{LIGOScientific:2026wfs}. The setup of our population analysis, including sensitivity and parameter estimates, follows Ref.~\cite{LIGOScientific:2026ctl}. Full details are given in the \ac{EM} and further results in the \ac{SM}~\cite{SupplementalMaterial}.

We decompose the distribution of primary mass $m_1$, mass ratio $q$, effective aligned \cite{Racine:2008qv} and precessing \cite{Schmidt:2014iyl, Gerosa:2020aiw} spins \cite{LIGOScientific:2026sit}, $\chieff$ and $\chip$, respectively, and merger redshifts $z$ as
\begin{equation}
    p(m_1, q, \chieff, \chip, z) = p(m_1, q)p(\chieff, \chip | m_1, q)p(z) \, .
    \label{eq: spins conditional on mass basic model}
\end{equation}
The redshift distribution is assumed to be uncorrelated with masses and spins and evolves according to the \textsc{Power Law Redshift} model \cite{Fishbach:2018edt, LIGOScientific:2026ctl}. We model $\ln p(m_1, q)$ as a normalized and pixelated Gaussian random field with a Mat\'ern covariance kernel using \PixelPop \cite{Heinzel:2024hva, Heinzel:2024jlc, Alvarez-Lopez:2025ltt}.

\begin{figure}
\centering
\includegraphics[width=\linewidth]{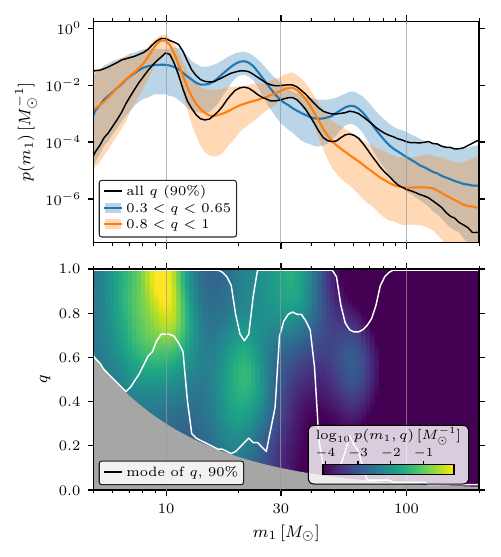}
\caption{Top: primary-mass distribution $p(m_1)$ for the \flexiblespins model. Black lines enclose the 90\% credible region, integrated over all mass ratios; colored shading and lines show 90\% uncertainties and medians, restricted to $0.3 < q < 0.65$ (blue) and $0.8 < q < 1$ (orange). Bottom: median joint distribution $p(m_1, q)$ (colored) and the 90\% credible region of the $q$ mode as a function of $m_1$ (white). The gray region is excluded by our minimum \ac{BH} mass of $3\,\Msun$.}
\label{fig: mass peaks}
\end{figure}

\begin{table}
\renewcommand{\arraystretch}{1.3}
\caption{Properties of the four mass features in the \flexiblespins model (medians and 90\% intervals; \gaussianspins values in the \ac{SM}). The locations $\mu$ and widths $\sigma$ are obtained from a Gaussian-plus-continuum fit to $p(m_1, q)$ around each feature (see SM). The means $\langle q \rangle$ and modes $q_{\rm mode}$ of the mass-ratio distribution are computed directly from the inferred $p(m_1, q)$ (not the fits) for $m_1$ integrated over $[8, 12]$, $[15, 25]$, $[28, 40]$, and $[45, 75]\,\Msun$. $\mathcal{O}_{\rm peak}$ is the posterior-to-prior odds that the merger rate rises into a window around the feature and falls after it, within the feature's mass-ratio range (see \ac{SM}).}
\label{tab: peaks}
\begin{ruledtabular}
\begin{tabular}{cccccc}
Peak [\Msun] &
$\mu$ [\Msun] & $\sigma$ [\Msun] & $\langle q \rangle$ & $q_{\rm mode}$ & $\mathcal{O}_{\rm peak}$ \\
\hline
$\sim\featTen$ & $\jointTenMuFlex$ & $\jointTenSigmaFlex$ & $\qWindowTenFlex$ & $\qModeWindowTenFlex$ & $\peakOddsFeatTenBFFlex$ \\
$\sim\featTwenty$ & $\jointTwentyMuFlex$ & $\jointTwentySigmaFlex$ & $\qWindowTwentyFlex$ & $\qModeWindowTwentyFlex$ & $\peakOddsFeatTwentyBFFlex$ \\
$\sim\featThirtyFive$ & $\jointThirtyFiveMuFlex$ & $\jointThirtyFiveSigmaFlex$ & $\qWindowThirtyFiveFlex$ & $\qModeWindowThirtyFiveFlex$ & $\peakOddsFeatThirtyFiveBFFlex$ \\
$\sim\featSixty$ & $\jointSixtyMuFlex$ & $\jointSixtySigmaFlex$ & $\qWindowSixtyFlex$ & $\qModeWindowSixtyFlex$ & $\peakOddsFeatSixtyBFFlex$ \\
\end{tabular}
\end{ruledtabular}
\end{table}

To test modeling assumptions, we model the conditional $p(\chieff, \chip | m_1, q)$ using two different variations. Our \flexiblespins model treats $\ln p(\chieff, \chip | m_1, q)$ as a separate four-dimensional \PixelPop Mat\'ern Gaussian random field normalized in each $(m_1,q)$ pixel. Our \gaussianspins model treats $p(\chieff, \chip | m_1, q)$ as a bivariate Gaussian truncated to the physical domain of effective spins \cite{Iwaya:2024zzq}, whose location $(\mu_{\chieff}, \mu_{\chip})$, shape $(\sigma_{\chieff}, \sigma_{\chip})$, and correlation $\rho_{\chieff, \chip}$ parameters are each separate two-dimensional \PixelPop Mat\'ern Gaussian random fields over $(m_1, q)$. Semiparametric models of this kind robustly measure the means and widths of the spin distribution even when its detailed shape is unresolved~\cite{Isi:2022cii, Miller:2026jvo}.

\section{Mass features}

We show the inferred \ac{BBH} mass distribution in Fig.~\ref{fig: mass peaks}. We find four distinct primary-mass peaks: two for mass ratios $q \in [0.8, 1]$ and two more for $q \in [0.3, 0.65]$. In Table~\ref{tab: peaks}, we report the locations and extents of these features by fitting each with a local Gaussian mode plus a continuum, and quantify each as a local maximum by its posterior-to-prior odds $\mathcal{O}_{\rm peak}$ (full details in the \ac{SM}).

The global peak of the \ac{BH} mass spectrum is at $m_1 = \jointTenMuFlex\,\Msun$ and has a narrow width $\sigma = \jointTenSigmaFlex\,\Msun$ (cf. Refs.~\cite{LIGOScientific:2020kqk, Talbot:2018cva, Tiwari:2020otp, Edelman:2021zkw, KAGRA:2021duu, Callister:2023tgi, LIGOScientific:2025pvj, LIGOScientific:2026ctl}). \ac{BBH} mergers here prefer equal-mass pairing, with mass-ratio mode $q_{\rm mode} = \qModeWindowTenFlex$ and mean $\langle q \rangle = \qWindowTenFlex$, consistent with Refs.~\cite{Farah:2023swu, LIGOScientific:2026ctl, Flanagan:2026ayy} and in mild tension with some claims of a mass-ratio distribution peaking away from unity at $\featTen\,\Msun$~\cite{Godfrey:2023oxb, Sadiq:2023zee, Sridhar:2025kvi, LIGOScientific:2025pvj}.

A second, broader peak is located at $m_1=\jointThirtyFiveMuFlex$ with width $\sigma=\jointThirtyFiveSigmaFlex$. This is consistent with earlier population analyses~\cite{Talbot:2018cva, LIGOScientific:2018jsj, LIGOScientific:2020kqk, KAGRA:2021duu, Farah:2023vsc} finding a peak with near-equal masses~\cite{Roy:2025ktr, Sridhar:2025kvi}, but at first glance challenges others that suggested the shape of $p(m_1)$ is ambiguous at $m_1\sim\featThirtyFive\,\Msun$, consistent with either a peak or a steepening of the distribution \cite{Farah:2023swu, Banagiri:2025dmy, LIGOScientific:2025pvj, LIGOScientific:2026ctl};
we actually reconcile both findings. For $q \in [0.8, 1]$, we observe strong evidence for a localized peak: the merger rate rises into the $30$--$35\,\Msun$ window as well as falling after it with posterior-to-prior odds $\mathcal{O}_{\rm peak} = \peakOddsGapHiBFFlex$. In the marginalized $p(m_1)$, however, the odds are reduced to an ambiguous $\mathcal{O}_{\rm peak} = \peakOddsGapAllBFFlex$ (see \ac{SM}).

For $q \in [0.3, 0.65]$, the mass spectrum instead peaks at $m_1 = \jointTwentyMuFlex\,\Msun$ and $\jointSixtyMuFlex\,\Msun$. Their mean mass ratios are $\langle q \rangle = \qWindowTwentyFlex$ and $\qWindowSixtyFlex$, respectively, and thus neither feature appears in the region $q \in [0.8, 1]$ of Fig.~\ref{fig: mass peaks}. This joint $(m_1,q)$ structure explains differing interpretations of the $\sim\featThirtyFive\,\Msun$ feature. The $\featTwenty\,\Msun$ feature populates the region between $\featTen\,\Msun$ and $\featThirtyFive\,\Msun$ at unequal mass ratios, filling in the rise toward $\featThirtyFive\,\Msun$ in the marginal distribution. Above the $\featThirtyFive\,\Msun$ peak, near-equal-mass mergers nearly vanish: the 99th percentile of $m_1$ is $\mOnePctNinetyNineHiFlex\,\Msun$ for $q \in [0.8, 1]$ but $\mOnePctNinetyNineLoFlex\,\Msun$ for $q \in [0.3, 0.65]$.

\section{Spin properties}

\begin{figure}
\centering
\includegraphics[width=\linewidth]{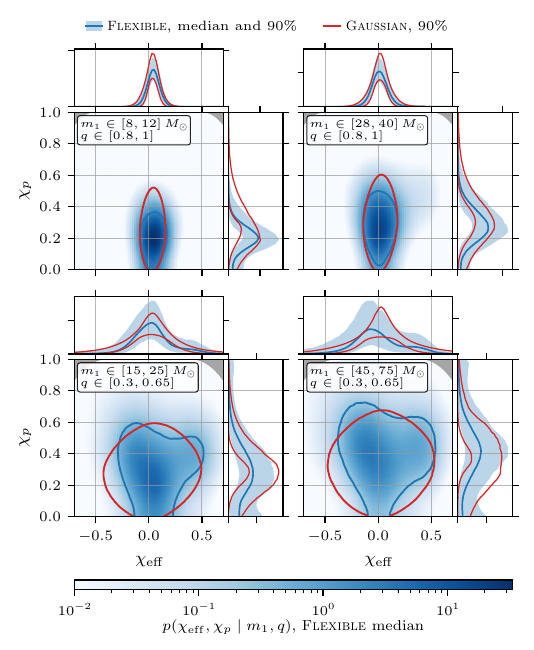}
\caption{The joint spin distribution $p(\chieff, \chip | m_1, q)$ in each mass feature. Near equal-mass features $q \in [0.8, 1]$ are at $m_1 \in [8, 12] \, \Msun$ (top left) and $m_1 \in [28, 40] \, \Msun$ (top right). Unequal-mass features $q \in [0.3, 0.65]$ are at $m_1 \in [15, 25] \, \Msun$ (bottom left) and $[45, 75] \, \Msun$ (bottom right). The central panel of each shows the median inferred joint $p(\chieff, \chip)$ averaged over the mass region and the side panels show the marginal $p(\chieff)$ (top) and $p(\chip)$ (right). The heatmap, blue contour (90\% region of the median), and blue curves (median and 90\% uncertainty) correspond to the \flexiblespins model, while the red contours and curves (90\% uncertainty) to the \gaussianspins model. The gray regions are forbidden by physical \ac{BH} spin limits.
}
\label{fig: spin peaks}
\end{figure}

\begin{table}
\renewcommand{\arraystretch}{1.3}
\caption{Means and standard deviations of $\chieff$ (restricted to $|\chieff|<0.8$) and $\chip$, and probabilities that the $\chieff$ mean is positive, for the \flexiblespins (top) and \gaussianspins (bottom) models within the four features: $\sim\featTen\,\Msun$ ($m_1 \in [8, 12]$) and $\sim\featThirtyFive\,\Msun$ ($m_1 \in [28, 40]\,\Msun$) for $q \in [0.8, 1]$; $\sim\featTwenty\,\Msun$ ($m_1 \in [15, 25]$) and $\sim\featSixty\,\Msun$ ($m_1 \in [45, 75]\,\Msun$) for $q \in [0.3, 0.65]$. The bottom row shows the expected values for \acp{BBH} that have 2G primaries with remnant spins $\approx0.69$, 1G secondaries with $q\approx0.5$, and isotropically distributed spin orientations.}
\label{tab: spins}
\begin{ruledtabular}
\small
\setlength{\tabcolsep}{3pt}
\begin{tabular}{c@{\hspace{6pt}}cccccc}
\multicolumn{2}{c}{\shortstack{Feature\\{[\Msun]}}} & \shortstack{$\mu_{\chieff}$\\$>0$} & $\mu_{\chieff}$ & $\sigma_{\chieff}$ & $\mu_{\chip}$ & $\sigma_{\chip}$ \\
\hline
\multirow{4}{*}{\rotatebox{90}{\flexiblespins}} & $\featTen$ & $\peakSpinTenPEffPosFlex\%$ & $\peakSpinTenEffMeanCoreFlex$ & $\peakSpinTenEffSdCoreFlex$ & $\peakSpinTenPMeanFlex$ & $\peakSpinTenPSdFlex$ \\
& $\featThirtyFive$ & $\peakSpinThirtyFivePEffPosFlex\%$ & $\peakSpinThirtyFiveEffMeanCoreFlex$ & $\peakSpinThirtyFiveEffSdCoreFlex$ & $\peakSpinThirtyFivePMeanFlex$ & $\peakSpinThirtyFivePSdFlex$ \\
& $\featTwenty$ & $\peakSpinTwentyPEffPosFlex\%$ & $\peakSpinTwentyEffMeanCoreFlex$ & $\peakSpinTwentyEffSdCoreFlex$ & $\peakSpinTwentyPMeanFlex$ & $\peakSpinTwentyPSdFlex$ \\
& $\featSixty$ & $\peakSpinSixtyPEffPosFlex\%$ & $\peakSpinSixtyEffMeanCoreFlex$ & $\peakSpinSixtyEffSdCoreFlex$ & $\peakSpinSixtyPMeanFlex$ & $\peakSpinSixtyPSdFlex$ \\
\hline
\multirow{4}{*}{\rotatebox{90}{\gaussianspins}} & $\featTen$ & $\peakSpinTenPEffPosGauss\%$ & $\peakSpinTenEffMeanCoreGauss$ & $\peakSpinTenEffSdCoreGauss$ & $\peakSpinTenPMeanGauss$ & $\peakSpinTenPSdGauss$ \\
& $\featThirtyFive$ & $\peakSpinThirtyFivePEffPosGauss\%$ & $\peakSpinThirtyFiveEffMeanCoreGauss$ & $\peakSpinThirtyFiveEffSdCoreGauss$ & $\peakSpinThirtyFivePMeanGauss$ & $\peakSpinThirtyFivePSdGauss$ \\
& $\featTwenty$ & $\peakSpinTwentyPEffPosGauss\%$ & $\peakSpinTwentyEffMeanCoreGauss$ & $\peakSpinTwentyEffSdCoreGauss$ & $\peakSpinTwentyPMeanGauss$ & $\peakSpinTwentyPSdGauss$ \\
& $\featSixty$ & $\peakSpinSixtyPEffPosGauss\%$ & $\peakSpinSixtyEffMeanCoreGauss$ & $\peakSpinSixtyEffSdCoreGauss$ & $\peakSpinSixtyPMeanGauss$ & $\peakSpinSixtyPSdGauss$ \\
\hline
\multicolumn{2}{c}{2G+1G} & -- & $0$ & $0.27$ & $0.54$ & $0.15$ \\
\end{tabular}
\end{ruledtabular}
\end{table}

The four features also differ in their inferred (effective) spin distributions, which we plot in Fig.~\ref{fig: spin peaks} and summarize in Table~\ref{tab: spins}. The $\sim\featTen\,\Msun$ peak is the only mass at which the mean $\mu_{\chieff} = \peakSpinTenEffMeanCoreFlex$ ($\peakSpinTenEffMeanCoreGauss$) of the $\chieff$ distribution is confidently positive, with $\peakSpinTenPEffPosFlex\%$ ($\peakSpinTenPEffPosGauss\%$) probability in the \flexiblespins (\gaussianspins) model. There, the $\chieff$ has narrow width $\sigma_{\chieff} = \peakSpinTenEffSdCoreFlex$ ($\peakSpinTenEffSdCoreGauss$). The precessing spins have mean $\mu_{\chip} = \peakSpinTenPMeanFlex$ ($\peakSpinTenPMeanGauss$), away from large in-plane spins. Altogether, this indicates that \acp{BBH} at $\sim\featTen\,\Msun$ have small, preferentially aligned spins. In the $\sim\featThirtyFive\,\Msun$ peak, the $\chieff$ distribution has mean $\mu_{\chieff} = \peakSpinThirtyFiveEffMeanCoreFlex$ ($\peakSpinThirtyFiveEffMeanCoreGauss$) and narrow width $\sigma_{\chieff} = \peakSpinThirtyFiveEffSdCoreFlex$ ($\peakSpinThirtyFiveEffSdCoreGauss$). The $\chip$ distribution is somewhat broader than at $\sim\featTen\,\Msun$, with slightly higher mean $\mu_{\chip} = \peakSpinThirtyFivePMeanFlex$ ($\peakSpinThirtyFivePMeanGauss$), but also concentrated towards low values. These effective-spin distributions thus imply an isotropic distribution of small spins.

In contrast, the unequal-mass features have broader effective-spin distributions. At the $\sim\featTwenty\,\Msun$ feature, $\mu_{\chieff} = \peakSpinTwentyEffMeanCoreFlex$ ($\peakSpinTwentyEffMeanCoreGauss$) and $\sigma_{\chieff} = \peakSpinTwentyEffSdCoreFlex$ ($\peakSpinTwentyEffSdCoreGauss$); at the $\featSixty\,\Msun$ feature, $\mu_{\chieff} = \peakSpinSixtyEffMeanCoreFlex$ ($\peakSpinSixtyEffMeanCoreGauss$) and $\sigma_{\chieff} = \peakSpinSixtyEffSdCoreFlex$ ($\peakSpinSixtyEffSdCoreGauss$). These widths are two to four times those of the near-equal-mass features and both are consistent with the value $\sigma_{\chieff} \approx 0.27$ expected from 2G+1G mergers. The precessing spins are also larger at the unequal-mass features and constrained more tightly than the prior: $\mu_{\chip} = \peakSpinTwentyPMeanFlex$ and $\peakSpinSixtyPMeanFlex$ for the $\sim\featTwenty\,\Msun$ and $\sim\featSixty\,\Msun$ features, respectively (cf. $\mu_{\chip} = \peakSpinTwentyPMeanPriorFlex$ under the prior). Previous results have suggested there may be an asymmetric overdensity at $\chieff \sim 0.4$ \cite{Wang:2021clu, Li:2025rhu, Flanagan:2026ayy, Alvarez-Lopez:2026ymo, Rinaldi:2026nyb, Mould:2026hfh}; here we find a similar feature  (though not confidently) confined to unequal mass ratios and $0.2\lesssim \chip \lesssim 0.6$.

Together, the narrow spins of the near-equal-mass features and the broad spins of the unequal-mass features explain the broadening of the effective-spin distributions toward unequal masses~\cite{Callister:2021fpo, Mould:2022ccw, Adamcewicz:2023mov, LIGOScientific:2026ctl} and correlations or transitions in its structure over primary mass~\cite{Mould:2022ccw, Pierra:2024fbl, Antonini:2025ilj, Tong:2025xir, Plunkett:2026pxt, Flanagan:2026ayy, Alvarez-Lopez:2026ymo}; see also the \ac{SM}.

\section{Testing hierarchical mergers}

The mass ratios and spins of the unequal-mass features qualitatively match predictions of dynamically assembled 2G+1G mergers with isotropic spins: $\mu_{\chieff} \approx 0$, $\sigma_{\chieff} \approx 0.27$, $\mu_{\chip} \approx 0.54$, and $\sigma_{\chip} \approx 0.15$ (see Table~\ref{tab: spins} and the \ac{SM}). The effective aligned spins ($\chieff$) in the $\featTwenty\,\Msun$ and $\featSixty\,\Msun$ features are consistent with these predictions. The mean precessing spin ($\chip$) for the $\featSixty\,\Msun$ feature, $\mu_{\chip} = \peakSpinSixtyPMeanFlex$, is also consistent, but in the $\featTwenty\,\Msun$ feature is slightly smaller than expected, with $\mu_{\chip} = \peakSpinTwentyPMeanFlex$. We expect this is partly due to prior preference for smooth distributions in our models, but note that the handful of events with $m_1\sim\featTwenty\,\Msun$ and well-measured precessing spins tend to have smaller $\chip$ than expected for 2G+1G mergers (see the \ac{SM} for population-reweighed posteriors for these events). A lower $\mu_{\chip}$ with a broad $\chieff$ is also what a mixture of 1G+1G and 2G+1G mergers would give \cite{Plunkett:2026pxt, Ray:2026qer}, while a pure 2G+1G population would trace an arc in the $\chieff$--$\chip$ plane~\cite{Mapelli:2021syv, Baibhav:2021qzw}. Our models do not find such a feature, though it is not clear how well we should expect current GW catalogs to constrain it; we leave a more detailed $\chip$-based consistency analysis for future study.

If these two features do correspond to 2G+1G mergers, then it is natural to consider a connection between all four features~\cite{Tiwari:2020otp, Tiwari:2025oah, Li:2026iae, Mould:2026hfh}. Concretely, are the primary \acp{BH} of mergers in the $\featTwenty\,\Msun$ and $\featSixty\,\Msun$ features consistent with the typical remnants of equal-mass 1G+1G mergers from the $\featTen\,\Msun$ and $\featThirtyFive\,\Msun$ peaks, respectively, and are their secondary BHs consistent with typical $\featTen\,\Msun$ and $\featThirtyFive\,\Msun$ \acp{BH}?

\begin{figure}
\centering
\includegraphics[width=\linewidth]{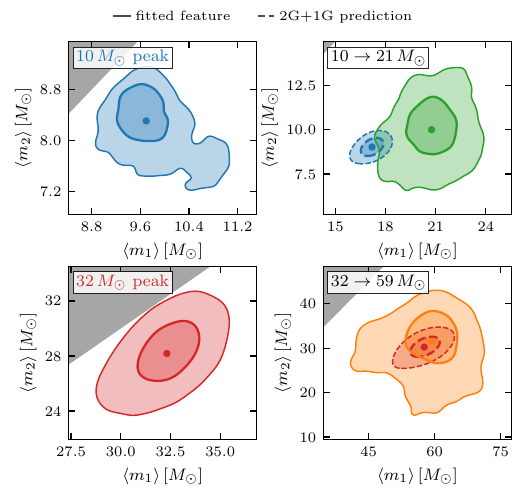}
\caption{Posteriors for the mean primary and secondary masses, $\langle m_1 \rangle$ and $\langle m_2 \rangle$, extracted from the Gaussian fits to each of the four features identified in $p(m_1, q)$ from the \flexiblespins model (solid lines): $\sim\featTen\,\Msun$ (top left, blue), $\sim\featThirtyFive\,\Msun$ (bottom left, red), $\sim\featTwenty\,\Msun$ (top right, green), and $\sim\featSixty\,\Msun$ (bottom right, orange). Predictions for 2G+1G mergers (dashed lines) are made by pairing a 2G remnant and a 1G \ac{BH} from $\sim\featTen\,\Msun$ (top right, blue) and $\sim\featThirtyFive\,\Msun$ (bottom right, red) \acp{BBH}. Enclosed are 50\% and 90\% credible regions. In the top-right panel, predicted 2G+1G primary masses are smaller than inferred masses at $\pairTenTwentyHiAboveRemnantFlex\%$ credibility.}
\label{fig: bookkeeping}
\end{figure}

To check, we use our Gaussian fits to the four features (Table~\ref{tab: peaks}) and predict the merger-remnant properties using the fitting formula of Ref.~\cite{Jimenez-Forteza:2016oae}. We show the results in Fig.~\ref{fig: bookkeeping}.
We find that the secondary masses for binaries with $m_1\sim\featTwenty\,\Msun$ and  $m_1\sim\featSixty\,\Msun$ are consistent with \acp{BH} from the $\sim\featTen\,\Msun$ and $\sim\featThirtyFive\,\Msun$ peaks, respectively. The average primary mass in the $\sim\featSixty\,\Msun$ feature ($\jointSixtyMuFlex\,\Msun$) is consistent with remnants from \acp{BBH} in the $\sim\featThirtyFive\,\Msun$ feature ($\pairThirtyFiveSixtyMRemMeanFlex\,\Msun$), the former being greater than the latter with $\pairThirtyFiveSixtyHiAboveRemnantFlex\%$ probability. On the other hand, the average primary mass in the $\sim\featTwenty\,\Msun$ feature ($\jointTwentyMuFlex\,\Msun$) is larger than that predicted for remnants of mergers from the $\sim\featTen\,\Msun$ feature ($\pairTenTwentyMRemMeanFlex\,\Msun$) with probability $\pairTenTwentyHiAboveRemnantFlex\%$, calling into question the causal link between the equal-mass $\sim\featTen\,\Msun$ and unequal-mass $\sim\featTwenty\,\Msun$ feature via hierarchical mergers.

\section{Discussion}

We have identified four features in the \ac{BBH} population: the $m_1\sim\featTen\,\Msun$ peak with small, positive $\chieff$ and the $m_1\sim\featThirtyFive\,\Msun$ with small, isotropic spins, both with preferentially equal-mass pairing, and a pair of peaks at $m_1\sim\featTwenty\,\Msun$ and $m_1\sim\featSixty\,\Msun$ with unequal mass ratios and broad spin distributions. The presence of these four features in the two-dimensional mass distribution is commensurate with other studies \cite{LIGOScientific:2025pvj, LIGOScientific:2026ctl, Sadiq:2023zee, Heinzel:2024hva, Tiwari:2025oah, DeRenzis:2026hcp, Guttman:2026cnv, Callister:2026llp}, but here we characterize in detail their joint four-dimensional form with two effective spins.

The $\featTen\,\Msun$ peak may be explained as \ac{BH} remnants from stellar evolution: in several models, failed supernovae leave $\sim9\,\Msun$ \acp{BH}, especially if a binary companion has stripped their hydrogen envelope~\cite{Sukhbold:2015wba, Woosley:2019nnp, Schneider:2023mxe, Laplace:2024kba, Legred:2026oiz}. \acp{BH} in X-ray and \textit{Gaia} non-interacting binaries also sit at similar masses~\cite{Ozel:2010su, 2026arXiv260935999Y, 2026arXiv261204279G, Chattopadhyay:2026fah, Rinaldi:2026lnk}, hinting that binary interactions may not play a strong role in setting the mass of this peak \cite{Vijaykumar:2026zpp, Shariat:2026mrz}. Mergers with two such \acp{BH} could be assembled from isolated stellar evolution through stable mass transfer~\cite{vanSon:2022myr} or common-envelope evolution~\cite{Belczynski:2016obo, Stevenson:2017tfq}, spun up via tides~\cite{Kushnir:2016zee, Zaldarriaga:2017qkw, Hotokezaka:2017esv, Qin:2018vaa, Bavera:2020inc, Bavera:2020uch}, and (partially) misaligned with kicks~\cite{Kalogera:1999tq, Gerosa:2018wbw, Steinle:2020xej, Tauris:2022ggv, Baibhav:2024rkn, Dossena:2026cwf} or a tertiary companion via Kozai-Lidov resonances~\cite{Antonini:2017tgo, Liu:2018nrf}. Owing to the preference for positive aligned spin $\chieff$, formation of these sources in dynamical environments would require preferential preservation of natal spin alignment in stellar clusters~\cite{Corsaro:2017spin, Trani:2021lcv, Banerjee:2023ycw, Healy:2023spin, Kiroglu:2025bbp, Dossena:2026cwf}, or other spin-aligning mechanisms such as in \ac{AGN} disks~\cite{Tagawa:2020dxe, Secunda:2020mhd, Wang:2021yjf, McKernan:2021nwk, Santini:2023ukl}.
We regard the presence of negative $\chieff$ and nonzero precession $\chip >0$ at $m_1\sim \featTen\,\Msun$ as tentative: the continuous models and likelihood regularization techniques (\ac{SM}) imply that a strictly positive underlying $\chieff$ distribution would lead to similar constraints \cite{Callister:2023tgi, Alvarez-Lopez:2025ltt, Mould:2026sww}. If confirmed, it would suggest the $m_1\sim \featTen\,\Msun$ \ac{BBH} cannot be formed exclusively through the canonical isolated binary formation scenario, instead hinting at misaligning kicks \cite{Kalogera:1999tq, Gerosa:2018wbw, Steinle:2020xej, Baibhav:2024rkn, Dossena:2026cwf}, triples \cite{Antonini:2017tgo, Liu:2018nrf, Rodriguez:2018jqu, Stegmann:2025zkb}, or a subset formed dynamically \cite{Rodriguez:2016vmx, Mapelli:2021gyv, Trani:2021lcv, Ye:2025ano}.

Previous work has suggested that the $\sim\featThirtyFive\,\Msun$ feature is too low mass to be caused by a pileup of \ac{BH} remnants from pulsational pair-instability supernovae~\cite{Talbot:2018cva, Hendriks:2023yrw, Golomb:2023vxm, Roy:2025ktr}. We observe that the mass spectrum for mass ratios $q>0.8$ does drop off rapidly above this feature, consistent with a dearth of remnants due to the pair instability~\cite{Barkat:1967zz, Heger:2001cd, Belczynski:2016jno, Woosley:2016hmi, Marchant:2018kun, Farmer:2019jed}. The symmetric $\chieff$ distribution and equal masses in this feature could be explained by isotropically redistributed spins and dynamical pairing of sources in dense stellar clusters~\cite{Sigurdsson:1993zrm, Sigurdsson:1993tui, Rodriguez:2016kxx, Rodriguez:2016vmx, Kremer:2019iul, Antonini:2022vib, Sridhar:2025kvi}, but would require significant tilting of the orbital plane in isolated binaries which be possible through natal kicks~\cite{Steinle:2020xej, Baibhav:2024rkn, Dossena:2026cwf} or a tertiary companion~\cite{Antonini:2017tgo, Liu:2018nrf, Stegmann:2025zkb}.

A dearth of stellar-born \acp{BH} above $\sim 45\,\Msun$ due to the pair instability \cite{Mould:2022ccw, Wang:2022gnx, Antonini:2024het, Tong:2025wpz, Antonini:2025ilj, Mould:2026sww} would favor a hierarchical origin for the $\sim\featSixty\,\Msun$ feature \cite{Ginat:2026awh}. Its masses, mass ratios, and effective spins are all naturally explained by hierarchical 2G+1G mergers. A stellar origin is harder to accommodate. Although the onset of the pair-instability gap is uncertain \cite{Farmer:2020xne, Olejak:2026nhy}, a $\sim\featSixty\,\Msun$ remnant lies above the maximum \ac{BH} mass of most single-star models \cite{Farmer:2019jed}. Stellar collisions~\cite{DiCarlo:2019fcq, Kremer:2020wtp} or accretion in \ac{AGN} disks~\cite{Tagawa:2020qll} could place \acp{BH} in the gap without a previous merger, but must still explain the large spins and unequal mass ratios. Accretion onto the first-born \ac{BH} of an isolated binary is unlikely to help: mass-transfer phases are too short for Eddington-limited accretion to add much mass, even super-Eddington accretion rarely populates the gap~\cite{vanSon:2020zbk}, and such accretion would align the spins with the orbit~\cite{Shao:2022jzo}, unlike the broad $\chieff$ we find. Finally, the preference for unequal-mass pairing may partly reflect how the primary and secondary \ac{BH} are identified in each binary~\cite{Antonini:2026yzo, Roy:2026tce}.

The unequal-mass feature at $\featTwenty\,\Msun$ is harder to explain. The hierarchical-mergers hypothesis does not fit cleanly: primary masses are larger than expected for remnants of equal-mass $\sim \featTen\,\Msun$ \ac{BBH} mergers (Fig.~\ref{fig: bookkeeping}) and the mean $\chip$ may be smaller than expected for 2G+1G mergers. Hierarchical mergers are not yet ruled out as an origin for this feature, though: they may not be the products of equal-mass mergers of $\sim\featTen\,\Msun$ BHs or could involve even higher-generation remnants \cite{Tiwari:2026bvx}. Alternatively, \acp{BBH} with $\sim \featTwenty\,\Msun$ primaries may not be solely hierarchical in origin, as both field and cluster channels can produce \acp{BH} in this mass range. However, no single channel can produce all properties of this feature. Isolated evolution rarely forms unequal-mass binaries with a highly spinning BH unless accretion is highly super-Eddington~\cite{Zevin:2022wrw}, in which case $\chieff$ is large and positive~\cite{Briel:2026qas}, in disagreement with the broad distributions centered near zero that we find at $\featTwenty\,\Msun$. Triples~\cite{Stegmann:2021jen, Dorozsmai:2025jlu, Bruenech:2026bkv} can help by misaliging spins with the orbit and driving $\chieff$ toward zero~\cite{Antonini:2017tgo, Rodriguez:2018jqu, Liu:2019gdc, Stegmann:2025zkb}, but do not change spin magnitudes, so on their own cannot explain the large spins at $\featTwenty\,\Msun$. Triples may explain unequal mass ratios, though the expected mass ratios are model dependent~\cite{Su:2021ogc, Martinez:2021tmr, Stegmann:2026rvs}. Some stellar models predict a second \ac{BH} mass peak near $\sim16\,\Msun$ (in addition to a peak at $\sim 8\,\Msun$) and a possible gap between $\sim10$--$12\,\Msun$~\cite{Woosley:2019nnp, Schneider:2023mxe}, with some evidence from GW data \cite{Tiwari:2025lit, Toubiana:2023egi, Galaudage:2024meo, Legred:2026oiz, Guttman:2026cnv}. Such \acp{BH} could make up the $\sim\featTwenty\,\Msun$ feature, but it is again unclear how their spin magnitudes would become large.

Taken together, the four features here still paint an incomplete picture of \ac{BBH} formation. No single formation channel~\cite{Mapelli:2021taw, Mandel:2021smh} explains all four features and their observed properties and, furthermore, consistency with one channel does not rule out alternative theories. Complementary studies made available at the time of our work reach similar conclusions \cite{Callister:2026llp, Alvarez-Lopez:2026aiw, Dent:2026bmy}. Ultimately, we hope the high-resolution, four-dimensional population properties agnostically inferred here---the location, mass-ratio pairing, and $(\chieff, \chip)$ distribution of each feature---will guide future theoretical work to understand the formation of stellar-mass \ac{BBH} mergers.

\vspace{\baselineskip}
\section{Acknowledgments}

We thank:
Soumendra Kishore Roy for performing the internal \ac{LVK} document review;
Saavik Ford and Barry McKernan for sharing their theoretical expertise;
Tom Callister, Celine Mayer, Salvatore Vitale, Sof{\'i}a Alvarez-L{\'o}pez, Ben Farr, and Ivan Juarez-Reyes for coordinating the submission of this work alongside their own; and
Sharan Banagiri, Amanda Farah, Will Farr, Elizabeth Flanagan, Nir Guttman, Asad Hussain, Max Isi, Konstantin Leyde, Mukesh Singh, Colm Talbot, and Noah Wolfe for discussions.
JH is supported by the Simons Foundation Flatiron research fellowship.
MM is supported by a Research Fellowship from the Royal Commission for the Exhibition of 1851.
The computations in this work were performed on the Rusty cluster at the Flatiron Institute, a division of the Simons Foundation.
This research has made use of data or software obtained from the Gravitational Wave Open Science Center (gwosc.org), a service of the LIGO Scientific Collaboration, the Virgo Collaboration, and KAGRA, and is based upon work supported by NSF's LIGO Laboratory, which is a major facility fully funded by the National Science Foundation.

\vspace{\baselineskip}
\section{Data availability}

Data will be made available upon publication.

\vspace{\baselineskip}
\section{AI use disclosure}

We used Claude Opus 5.5, a large language model from Anthropic, for programming inference and figure scripts, as well as for formatting tables and catching grammatical mistakes in the text, which were manually checked.

\nocite{fabbri_reconstructing_2025, Galaudage:2019jdw, Moore:2021xhn, Plunkett:2026aiq, LIGOScientific:2025rid, LIGOScientific:2025brd, Vijaykumar:2026zjy, Vehtari:2021rhat, Kumar:2019arviz}

\bibliography{main}

\onecolumngrid
\vspace{0.5cm}
\begin{center}
{\bf\large End Matter}
\end{center}
\vspace{0.2cm}
\twocolumngrid

Here, we describe the data, the likelihood and the population models. Further results, including the comparison with previously reported features and correlations, are in the \ac{SM}.

\section{Data and likelihood}
\label{em: data}

We use the same 259 \acp{BBH} with \ac{FAR} $< 1\peryear$ as Ref.~\cite{LIGOScientific:2026ctl}. For each event we take \textsc{NRSur7dq4}~\cite{Varma:2019csw} samples where available, otherwise \textsc{Mixed} samples (O1--O4a) or \textsc{IMRPhenomXPHM-SpinTaylor}~\cite{Pratten:2020ceb, Colleoni:2024knd} (O4b), as in their default analysis, and convert the \ac{PE} prior density to $(\ln m_1, q, \chieff, \chip, z)$ \cite{gwtc1_pe, ligo_scientific_collaboration_and_virgo_2022_6513631, ligo_scientific_collaboration_and_virgo_2023_8177023, ligo_scientific_collaboration_and_virgo_2026_17602505, ligo_scientific_collaboration_and_virgo_2026_20348005, ligo_scientific_collaboration_and_virgo_2026_20348006}. We estimate the selection function with the sensitivity injections released with \ac{GWTC-5}~\cite{LIGOScientific:2026ctl, ligo_scientific_collaboration_2026_19500052, Essick:2025zed}, with the same detection threshold as the events~\cite{Essick:2025zed}. Samples and injections are restricted to $m_1 \in [3, 200]\,\Msun$ and $z < 1.9$, and $q > 3\,\Msun/m_1$. We keep at most 20,000 \ac{PE} samples per event (but are forced to use fewer for events without 20,000 independent posterior samples). We must also throw out posterior samples which lie in a bin without any observed selection samples, otherwise the likelihood is unstable and can put infinite density in the single bin. These only affect a small number of samples: we drop fewer than $0.1\%$ of samples and at most 2.3\% for one event.

The scale-free likelihood for the population hyperparameters $\Lambda$ is estimated as~\cite{Mandel:2018mve, Thrane:2018qnx, Vitale2020, Essick:2023upv}
\begin{align}
    \ln \mathcal{L}(\Lambda) &= \sum_{i=1}^{N_{\rm obs}} \ln \hat{\mathcal{L}}_i(\Lambda) - N_{\rm obs} \ln \hat{\xi}(\Lambda), \\
    \hat{\mathcal{L}}_i &= \frac{1}{N_{{\rm PE}, i}} \sum_{j=1}^{N_{{\rm PE}, i}} \frac{p(\theta_{ij} \mid \Lambda)}{\pi(\theta_{ij})}, \\
    \hat{\xi} &= \frac{1}{N_{\rm inj}} \sum_{k\,\in\,\rm found} \frac{p(\theta_k \mid \Lambda)}{p_{\rm draw}(\theta_k)},
\end{align}
where $\theta_{ij}$ are the $N_{{\rm PE}, i}$ samples of event $i$ with \ac{PE} prior $\pi$, and $\theta_k$ the found injections out of $N_{\rm inj}$ generated, with draw density $p_{\rm draw}$. The Monte Carlo estimates have variance $\sigma^2_{\ln \mathcal{L}} = \sum_i N_{{\rm eff}, i}^{-1} + N_{\rm obs}^2 N_{\rm eff, sel}^{-1}$, with $N_{{\rm eff}, i}$ and $N_{\rm eff, sel}$ the effective sample sizes of the event and injection weights~\cite{Farr:2019rap, Essick:2022ojx, Talbot:2023pex}. We require $N_{{\rm eff}, i} \geq 100$ for every event and impose no threshold on $\sigma^2_{\ln\mathcal{L}}$ (see \ac{SM}), while we find $N_{\rm eff, sel} \gg N_\mathrm{obs}$ \cite{Farr_2019} across our posteriors. We correct $\ln \mathcal{L}$ for the leading-order bias of $1/\hat{\xi}^{N_{\rm obs}}$ following Ref.~\cite{Heinzel:2025ogf}. We compare alternative likelihood estimator convergence thresholds in the \ac{SM}.

\section{Population models}
\label{em: models}

All fields below are Mat\'ern Gaussian random fields on a regular grid, generalizing the conditional autoregressive prior of \PixelPop~\cite{Heinzel:2024jlc}. The Mat\'ern Gaussian random field (as a stationary process) has a diagonal covariance in the eigenbasis of the grid Laplacian (which are just cosine modes, using zero-derivative Neumann boundary conditions), and the spectrum is determined by a few free parameters: a marginal field amplitude $s$, a smoothness $\nu$, and a correlation range $\ell_d$ along each axis $d$. Unless stated otherwise, the priors are $\ln\nu \sim \mathcal{N}(0, 0.5)$, $\ln s \sim \mathcal{N}(0, 2)$ and $\ln \ell_d \sim \mathcal{U}(0, \ln N_d)$, with $N_d$ the number of bins along axis $d$. The construction is described in more detail in Ref.~\cite{Heinzel:matern_dcc}.

The mass distribution is defined as $p(\ln m_1, q) \propto e^{L(\ln m_1, q)}\, \Theta(q m_1 - 3\,\Msun)$, with $L$ a two-dimensional Mat\'ern field on $100 \times 100$ bins uniform in $\ln m_1 \in [\ln 3, \ln 200]$ and $q \in [0, 1]$, keeping all $10^4$ modes. The redshift distribution is $p(z) \propto \frac{dV_c}{dz} \frac{1}{1+z} (1 + z)^{\lambda}$ on $z < 1.9$, independent of mass and spin, with $\lambda \sim \mathcal{U}(-10, 10)$. We experimented with correlated redshift models and found no positive evidence for correlations.

The spin distributions are defined conditionally as $p(\chieff, \chip | m_1, q)$. We explored two spin distribution models, the \flexiblespins and the \gaussianspins model. Both give qualitatively similar results; the \flexiblespins model is intended to measure the shape of the bivariate spin distribution and how it varies with mass, while the \gaussianspins model is intended for an unbiased estimation of the spin distribution \textit{moments} (means and standard deviations, as well as correlation between $\chieff$ and $\chip$) as a function of mass (see, e.g., Refs.~\cite{Isi:2022cii, Miller:2026jvo}). Each spin distribution is normalized over the physically allowed $(\chieff, \chip)$ domain \cite{Iwaya:2024zzq}), where the normalization must be done separately for every $(m_1, q)$ bin. If $F$ denotes the four-dimensional Mat\'ern \PixelPop field, 
\begin{equation}
\begin{split}
\ln p(\chieff, \chip \mid m_1, q) = F -
\\
\LSE_{(\chieff, \chip)} \big[ F
+ \ln f_b(\chieff, \chip; q) + \ln(d\chieff \,d\chip) \big]
\, ,
\end{split}
\end{equation}
where $\LSE$ is the log-sum-exp over the $(\chieff, \chip)$ axes and $f_b(\chieff, \chip; q)$ is the fraction of each $(\chieff, \chip)$ bin inside the physical domain at mass ratio $q$ (mostly 0 or 1, except for bins that lie on the boundary). The bin widths are $d\chieff = 0.02$ and $d\chip = 0.01$. We approximate the \gaussianspins normalization with this binned representation over $100\times100$ bins, while the \flexiblespins model normalization is exact, as the model is already defined on the binned space.

\subsection{The \flexiblespins model}
\label{em: flexible}

$F$ is a four-dimensional Mat\'ern field, factorized over the mass plane,
\begin{equation}
\begin{split}
    F(\ln m_1, q, \chieff, \chip) = \sum_{\vec{k} \neq  (\cdot,\cdot,0,0)}^{\vec{K}_{\rm max}}\bigg[ A_{\vec{k}}(s, \nu, \vec{\ell})\\ v^{(m)}_{k_1}(\ln m_1)\, v^{(q)}_{k_2}(q) 
    v^{(\chieff)}_{k_3}(\chieff)\,v^{(\chip)}_{k_4}(\chip)\bigg],
\end{split}
\end{equation}
where $v^{(m)}_{k_1}$ and $v^{(q)}_{k_2}$ are the cosine modes along the two mass axes, and $v^{(\chieff)}_{k_3}(\chieff)$ and $v^{(\chip)}_{k_4}(\chip)$ are the cosine modes along the $(\chieff, \chip)$ axes. $A_{\vec{k}}(s, \nu, \vec{\ell})$ are amplitudes of the Fourier modes, which are drawn from standard normal priors scaled by the Mat\'ern spectral density under the kernel parameters \cite{Heinzel:matern_dcc}. We set $\vec{K}_{\rm max} = (10,10,100,100)$, keeping only the $10$ lowest modes for primary mass and mass ratio, reflecting the assumption that the spin distribution should not evolve too rapidly over the masses. This also keeps the total number of free parameters at $\sim 10^6$; large, but not prohibitive for the \ac{NUTS} \cite{Hoffman:2014nuts, Betancourt:2017ebh} of \textsc{NumPyro} \cite{Bingham:2019pyro, Phan:2019numpyro}. With the $10$ lowest modes, the spin distribution varies on scales of about $0.4$ in $\ln m_1$ and $0.1$ in $q$. We also exclude all constant $(k_3, k_4)= (0, 0)$ modes, which only affect the overall scale of the spin distribution as a function of mass; this is fixed by mass-dependent normalization, and so we exclude these modes from the sampling.

\subsection{The \gaussianspins model}
\label{em: gaussian}

This is a bivariate Gaussian in $(\chieff, \chip)$, truncated to the physical domain and normalized in every $(m_1, q)$ bin as above, with location parameters $(\mu_{\chieff}$, $\mu_{\chip})$, widths $(\sigma_{\chieff}$, $\sigma_{\chip})$ and correlation $\rho_{\chieff, \chip}$. Each of the five parameters $\theta_i \in \{\mu_{\chieff}, \mu_{\chip}, \ln\sigma_{\chieff}, \ln\sigma_{\chip}, \operatorname{tanh}^{-1}\rho_{\chieff, \chip}\}$ is a two-dimensional Mat\'ern field over the full $100 \times 100$ $(\ln m_1, q)$ grid, $\theta_i = c_i + f_i(\ln m_1, q)$, with the constant mode $c_i$ sampled independently. Each field $f_i$ has its own amplitude $s_i$ and ranges, while the smoothness parameter is shared (it is poorly measured anyway). The widths are rescaled as $\sigma \to (\sigma^2 + 0.02^2)^{1/2}$, enforcing that the width cannot be smaller than a single spin bin. The priors for the constant modes are $c_{\mu_{\chieff}} \sim \mathcal{U}(-0.5, 0.5)$, $c_{\mu_{\chip}} \sim \mathcal{U}(0, 1)$, $c_{\ln\sigma} \sim \mathcal{U}(\ln 0.03, 0)$ for both widths, and $c_{\operatorname{tanh}^{-1}\rho_{\chieff, \chip}} \sim \mathcal{U}(-2, 2)$, with $\ln s_i \sim \mathcal{N}(\ln 0.1, 1)$ for the two means and $\ln s_i \sim \mathcal{N}(\ln 0.5, 1)$ for the two log-widths and $\operatorname{tanh}^{-1}\rho_{\chieff, \chip}$: changes of $\sim 0.1$ in the means and of a factor $\sim e^{0.5}$ in the widths across the mass plane.

\subsection{Spin moments}
\label{em: moments}

We summarize the spin distribution by the mean and standard deviation of $\chieff$ and $\chip$ in each $(m_1, q)$ bin. Individual events rarely measure $|\chieff| > 0.8$, so the tails of $p(\chieff | m_1, q)$ there are set by the prior. Indeed the prior inflates the uncertainty at the boundaries (an effect discussed in Ref.~\cite{lindgren_explicit_2011}), and so we report the moments of $\chieff$ restricted to $|\chieff| < 0.8$. 

To ask whether a moment is informed by the data, we also often compare it with an empirical-Bayes prior: for each posterior sample we keep the kernel parameters and the mass field and redraw the spin field's white-noise coefficients (and, for the \gaussianspins model, the constants $c_i$) from their priors. These empirical-Bayes prior samples inform whether the kernel smoothness assumptions drive a particular measurement, versus how much the data measure away from the prior (see also Ref.~\cite{Heinzel:2024jlc}). 

\ifdefined\combinedpdf\expandafter \fi
}{}

\IfFileExists{supplemental.tex}{\ifdefined\combinedpdf  %

\clearpage
\onecolumngrid
\acresetall
\begin{center}
{\large\bfseries Supplemental Material:\\\papertitle}
\end{center}

\else

\documentclass[%
    aps,
    prd,
    reprint,
    superscriptaddress,
    nolongbibliography,
    nobibnotes,
    nofootinbib,
    linenumbers,
    amsmath,
    amssymb,
    onecolumn,
]{revtex4-2}

\IfFileExists{preamble.tex}{}{}

\begin{document}

\title{Supplemental Material:\\\papertitle}
\paperauthors
\date{\today}
\maketitle

\fi

\titleformat{\section}[block]{\normalfont\small\bfseries\filcenter}{\thesection.}{1em}{\MakeUppercase}
\titlespacing{\section}{0pt}{0.8cm plus 1ex minus .2ex}{0.5cm}
\titleformat{\subsection}[block]{\normalfont\small\bfseries\filcenter}{\thesubsection.}{1em}{}
\titlespacing{\subsection}{0pt}{0.8cm plus 1ex minus .2ex}{0.5cm}%
\titleformat{\subsubsection}[block]{\normalfont\small\itshape\filcenter}{\thesubsubsection.}{1em}{}
\titlespacing{\subsubsection}{0pt}{0.8cm plus 1ex minus .2ex}{0.5cm}

\setcounter{equation}{0}
\setcounter{figure}{0}
\setcounter{table}{0}
\setcounter{section}{0}
\renewcommand{\theequation}{S\arabic{equation}}
\renewcommand{\thefigure}{S\arabic{figure}}
\renewcommand{\thetable}{S\arabic{table}}
\renewcommand{\thesection}{S\Roman{section}}
\setcounter{secnumdepth}{3}            %
\renewcommand{\thesubsubsection}{\arabic{subsubsection}}\makeatletter\renewcommand{\p@subsubsection}{\thesection\,\thesubsection\,}\makeatother  %
\renewcommand{\thesubsection}{\Alph{subsection}}\makeatletter\renewcommand{\p@subsection}{\thesection\,}\makeatother  %
\renewcommand{\theHequation}{S\arabic{equation}}\renewcommand{\theHfigure}{S\arabic{figure}}\renewcommand{\theHtable}{S\arabic{table}}  %

This \ac{SM} gives further detail on the mass features. We discuss the fits to extract location and widths, peak significances, the nature of the $\featThirtyFive\,\Msun$ peak and the events behind each feature (Sec.~\ref{sm: peaks}). We also discuss the spin distribution, its correlations with mass and mass ratio and its comparison with the \ac{LVK} constraints in \ac{GWTC-5} \cite{LIGOScientific:2026ctl} (Sec.~\ref{sm: spins}). We discuss sampling, convergence and the Monte Carlo uncertainty of the likelihood in Sec.~\ref{sm: mc}. The data, likelihood and population models are described in the \ac{EM}.

\section{The mass features}
\label{sm: peaks}

\subsection{Peak fits}
\label{sm: peak fits}

\begin{figure*}
    \centering
    \includegraphics[width=\linewidth]{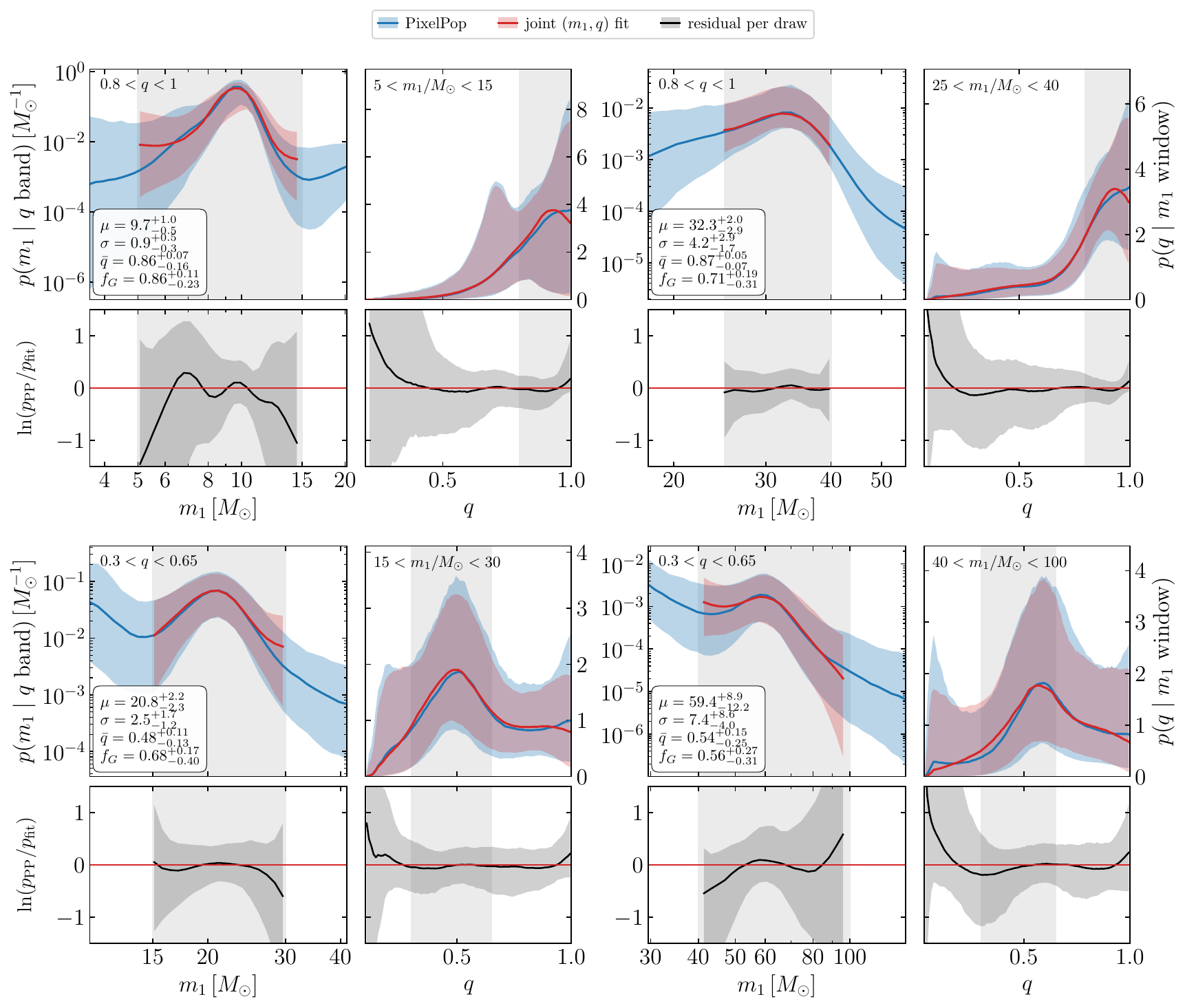}
    \caption{Joint $(m_1, q)$ fits (Table~I of the main text) against the inferred distribution, for the \flexiblespins model. On the left panels, we show the inferred (blue) primary mass distribution at mass ratios $0.8$--$1$ (top row) or $0.3$--$0.65$ (bottom row), compared to the fit integrated over the same mass ratios (red). In the right panels, we compare the inferred mass ratio distribution (blue) over the feature's fit window in $m_1$, compared to the fit (red). The gray shading shows the fitting window and mass-ratio range. The lower panels show the residual $\ln(p/p_{\rm fit})$ per posterior sample. Each fit is normalized like the inferred distribution of the same sample, so the residuals include any mismatch in amplitude. The \gaussianspins model gives a similar picture.}
    \label{fig: peak fits}
\end{figure*}

We fit each posterior sample's density in a window around each feature, $m_1 \in [5, 15]$, $[15, 30]$, $[25, 40]$ and $[40, 100]\,\Msun$ for the $\featTen$, $\featTwenty$, $\featThirtyFive$ and $\featSixty\,\Msun$ features, by minimizing the Kullback--Leibler divergence between the inferred density and the fit (similar to \citet{fabbri_reconstructing_2025}). On the windowed \textit{joint} distribution $p(m_1, q)$ over all mass ratios, we fit the two-dimensional model
\begin{equation}
    f(m_1, q) = A\, \mathcal{N}(m_1 \mid \mu, \sigma)\, \mathcal{TN}(q \mid \mu_q, \sigma_q) + B \Big(\frac{m_1}{m_{\rm ref}}\Big)^{-\alpha} \mathcal{TN}(q \mid \mu_q', \sigma_q'),
\end{equation}
where $\mathcal{TN}$ is a Gaussian mass ratio model, truncated on $[3\,\Msun/m_1, 1]$ and normalized for each $m_1$. The mean mass ratio of the fitted peak alone, $\langle q \rangle_{\rm fit}$, is the mean of $\mathcal{TN}(q \mid \mu_q, \sigma_q)$: $\jointTenQMeanFlex$, $\jointThirtyFiveQMeanFlex$, $\jointTwentyQMeanFlex$ and $\jointSixtyQMeanFlex$ for the $\featTen$, $\featThirtyFive$, $\featTwenty$ and $\featSixty\,\Msun$ features. This is not the $\langle q \rangle$ of Table~I of the main text and Table~\ref{tab: peaks gauss} (which is the mean over all mass ratios in a fixed $m_1$ window, and so also includes the continuum). We exclude samples whose fit puts $\mu$ or $\sigma$ on a boundary -- these have no peak in the window and are excluded. Fortunately, this happens only rarely: in the \flexiblespins model, the fits find a peak in $\jointTenPeakFracFlex\%$, $\jointThirtyFivePeakFracFlex\%$, $\jointTwentyPeakFracFlex\%$ and $\jointSixtyPeakFracFlex\%$ of samples for the $\featTen$, $\featThirtyFive$, $\featTwenty$ and $\featSixty\,\Msun$ features. Figure~\ref{fig: peak fits} compares them with the inferred distribution along both $m_1$ and $q$: they follow it to within its posterior uncertainty, with the largest per-sample residuals at the edges of the $\featTen\,\Msun$ window, where the fit overestimates the distribution at mass ratios $0.8$--$1$. Table~\ref{tab: peaks gauss} reports the analog of Table~I of the main text for the \gaussianspins spins model, which naturally does not affect the mass inference much.

\begin{table}[b]
    \caption{As Table~I of the main text, for the \gaussianspins model (medians and 90\% intervals).}
    \label{tab: peaks gauss}
    \begin{ruledtabular}
    \begin{tabular}{cccccc}
        Peak [\Msun] & $\mu$ [\Msun] & $\sigma$ [\Msun] & $\langle q \rangle$ & $q_{\rm mode}$ & $\mathcal{O}_{\rm peak}$ \\
        \hline
        $\sim\featTen$ & $\jointTenMuGauss$ & $\jointTenSigmaGauss$ & $\qWindowTenGauss$ & $\qModeWindowTenGauss$ & $\peakOddsFeatTenBFGauss$ \\
        $\sim\featTwenty$ & $\jointTwentyMuGauss$ & $\jointTwentySigmaGauss$ & $\qWindowTwentyGauss$ & $\qModeWindowTwentyGauss$ & $\peakOddsFeatTwentyBFGauss$ \\
        $\sim\featThirtyFive$ & $\jointThirtyFiveMuGauss$ & $\jointThirtyFiveSigmaGauss$ & $\qWindowThirtyFiveGauss$ & $\qModeWindowThirtyFiveGauss$ & $\peakOddsFeatThirtyFiveBFGauss$ \\
        $\sim\featSixty$ & $\jointSixtyMuGauss$ & $\jointSixtySigmaGauss$ & $\qWindowSixtyGauss$ & $\qModeWindowSixtyGauss$ & $\peakOddsFeatSixtyBFGauss$ \\
    \end{tabular}
    \end{ruledtabular}
\end{table}

\subsection{Significance}
\label{sm: significance}

\begin{figure*}
    \centering
    \includegraphics[width=\linewidth]{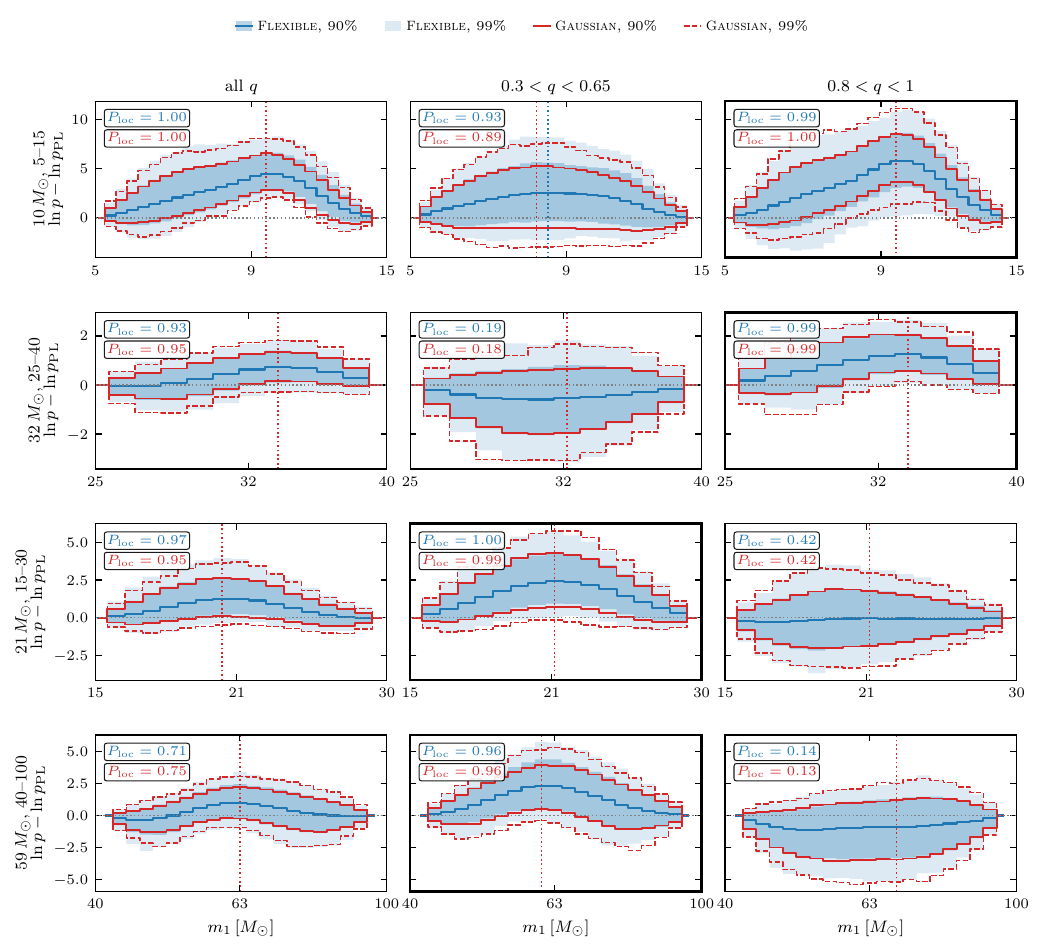}
    \caption{The excess $d(\ln m_1)$ over a local power law, per posterior sample, for every peak window (rows) in every mass ratio range (columns: all $q$, $0.3 < q < 0.65$, $0.8 < q < 1$), for the \flexiblespins (blue: 90\% and 99\%, median) and \gaussianspins (red: 90\% solid, 99\% dashed) models. We highlight each peak's ``own'' mass ratio range.}
    \label{fig: excess grid}
\end{figure*}

For each posterior sample, we take $p(\ln m_1, q \in Q)$ in each feature's fit window in $m_1$ (Sec.~\ref{sm: peak fits}), and $Q$ a mass-ratio range, and draw the line in $(\ln m_1, \ln p)$ between the centers of the window's first and last bins, that is, a power-law \textit{chord} between the upper and lower ends of the window. The excess is then defined as $d(\ln m_1) = \ln p(\ln m_1, q \in Q) - \mathrm{chord}(\ln m_1)$. We integrate it over the window, $D = \int d(\ln m_1)\, \mathrm{d}\ln m_1$, and report $P_{\rm loc} = P(D > 0)$, the fraction of posterior samples with a positive integrated excess, together with $m_{\rm loc}$, the mass at which $d$ is largest (Table~\ref{tab: excess}). Figure~\ref{fig: excess grid} shows $d$ for every window in every mass ratio range: the excess appears in each feature's own range, while the other ranges show what the statistic gives without a feature. We also report $P_{\rm loc}$ and $D$ under the empirical-Bayes prior. The $q > (3\,\Msun)/m_1$ constraint can shape the prior where it cuts through a window, but it typically only has a small effect, so $P_{\rm loc}^{\rm (prior)} \approx 50\%$ for every feature and $D^{\rm (prior)}$ is centered on zero. With 2000 posterior samples, $P_{\rm loc} \gtrsim 99\%$ is sensitive on the few samples with $D < 0$ (four for $P_{\rm loc} = 99.8\%$).

\begin{table}
    \caption{Excess over a local power law, each peak in its own mass ratio range (\flexiblespins model; medians and 90\% intervals). $P_{\rm loc}$: posterior probability that the excess integrated over the window, $D = \int d\, \mathrm{d}(\ln m_1)$, is positive; $m_{\rm loc}$: the mass of the largest excess. Wherever we write (prior), we report the quantity under the empirical-Bayes prior. $\mathcal{O}_{\rm loc}$ measures the posterior-to-prior odds ratio for $D > 0$ against $D < 0$.}
    \label{tab: excess}
    \begin{ruledtabular}
    \begin{tabular}{lcccccc}
        Peak & $m_{\rm loc}$ [\Msun] & $P_{\rm loc}$ & $P_{\rm loc}^{\rm (prior)}$ & $\mathcal{O}_{\rm loc}$ & $D$ & $D^{\rm (prior)}$ \\
        \hline
        $\featTen$ & $\peakTenExcessLocFlex$ & $\peakTenExcessPLocFlex\%$ & $\peakTenExcessPLocPriorFlex\%$ & $\peakTenExcessOddsFlex$ & $\peakTenExcessIntFlex$ & $\peakTenExcessIntPriorFlex$ \\
        $\featTwenty$ & $\peakTwentyExcessLocFlex$ & $\peakTwentyExcessPLocFlex\%$ & $\peakTwentyExcessPLocPriorFlex\%$ & $\peakTwentyExcessOddsFlex$ & $\peakTwentyExcessIntFlex$ & $\peakTwentyExcessIntPriorFlex$ \\
        $\featThirtyFive$ & $\peakThirtyFiveExcessLocFlex$ & $\peakThirtyFiveExcessPLocFlex\%$ & $\peakThirtyFiveExcessPLocPriorFlex\%$ & $\peakThirtyFiveExcessOddsFlex$ & $\peakThirtyFiveExcessIntFlex$ & $\peakThirtyFiveExcessIntPriorFlex$ \\
        $\featSixty$ & $\peakSixtyExcessLocFlex$ & $\peakSixtyExcessPLocFlex\%$ & $\peakSixtyExcessPLocPriorFlex\%$ & $\peakSixtyExcessOddsFlex$ & $\peakSixtyExcessIntFlex$ & $\peakSixtyExcessIntPriorFlex$ \\
    \end{tabular}
    \end{ruledtabular}
\end{table}

The most notable structures in Fig.~1 of the main text are not just the peaks in $m_1$ but also the change of the mass ratio distribution with $m_1$: near-equal masses at $\featTen$ and $\featThirtyFive\,\Msun$, unequal masses at $\featTwenty$ and $\featSixty\,\Msun$. We compute the significance of this mass ratio correlation by looking at the mean mass ratio $\langle q \rangle_W$ of the windowed $p(\ln m_1, q)$ over all allowed $q$, in the windows $W_{\featTen} = [8, 12]$, $W_{\featTwenty} = [15, 25]$, $W_{\featThirtyFive} = [28, 40]$ and $W_{\featSixty} = [45, 75]\,\Msun$, and the differences between them
\begin{equation}
    (\Delta q)_{\featTen,\featTwenty} = \langle q \rangle_{W_{\featTen}} - \langle q \rangle_{W_{\featTwenty}}, \quad
    (\Delta q)_{\featThirtyFive,\featTwenty} = \langle q \rangle_{W_{\featThirtyFive}} - \langle q \rangle_{W_{\featTwenty}}, \quad
    (\Delta q)_{\featThirtyFive,\featSixty} = \langle q \rangle_{W_{\featThirtyFive}} - \langle q \rangle_{W_{\featSixty}}.
\end{equation}
The prior is stationary in $(\ln m_1, q)$, but the $q > (3\,\Msun)/m_1$ constraint removes more low-$q$ support in $W_{\featTen}$ than elsewhere, which offsets $(\Delta q)_{\featTen,\featTwenty}$ to $\approx 0.07$ under the empirical-Bayes prior; the other two differences are centered under the prior within $0.03$ of zero. Table~\ref{tab: q contrast} lists $P(\Delta q > 0)$ under the posterior and under the empirical-Bayes prior, and the posterior-to-prior odds ratio for the sign of $\Delta q$, $\mathcal{O}_{\pm} = [P/(1-P)]/[P^{\rm (prior)}/(1-P^{\rm (prior)})]$. All three differences are $\approx 0.24$--$0.33$ in both models, with $P(\Delta q > 0) \geq 99\%$ and $\mathcal{O}_{\pm} = \qContrastThirtyFiveSixtyBFFlex$--$\qContrastThirtyFiveTwentyBFGauss$ ($\qContrastTenTwentyBFGauss$ for $(\Delta q)_{\featTen,\featTwenty}$ in the \gaussianspins model). Very large posterior-to-prior odds depend on the $\sim$2--20 posterior samples with $\Delta q < 0$ and hence are uncertain, sometimes by a factor of $\gtrsim 2$. 

\begin{table}
    \caption{Differences in the mean mass ratio between features: $\Delta q$ (median and 90\% interval), the posterior and empirical-Bayes prior probabilities that $\Delta q > 0$, and $\mathcal{O}_{\pm}$, the posterior-to-prior odds ratio for $\Delta q > 0$ against $\Delta q < 0$.}
    \label{tab: q contrast}
    \begin{ruledtabular}
    \begin{tabular}{llcccc}
        Model & Features & $\Delta q$ & $P(\Delta q > 0)$ & $P^{\rm (prior)}(\Delta q > 0)$ & $\mathcal{O}_{\pm}$ \\
        \hline
        \flexiblespins & $(\Delta q)_{\featTen,\featTwenty}$ & $\qContrastTenTwentyMedFlex$ & $\qContrastTenTwentyPFlex\%$ & $\qContrastTenTwentyPPriorFlex\%$ & $\qContrastTenTwentyBFFlex$ \\
         & $(\Delta q)_{\featThirtyFive,\featTwenty}$ & $\qContrastThirtyFiveTwentyMedFlex$ & $\qContrastThirtyFiveTwentyPFlex\%$ & $\qContrastThirtyFiveTwentyPPriorFlex\%$ & $\qContrastThirtyFiveTwentyBFFlex$ \\
         & $(\Delta q)_{\featThirtyFive,\featSixty}$ & $\qContrastThirtyFiveSixtyMedFlex$ & $\qContrastThirtyFiveSixtyPFlex\%$ & $\qContrastThirtyFiveSixtyPPriorFlex\%$ & $\qContrastThirtyFiveSixtyBFFlex$ \\
         \hline
        \gaussianspins & $(\Delta q)_{\featTen,\featTwenty}$ & $\qContrastTenTwentyMedGauss$ & $\qContrastTenTwentyPGauss\%$ & $\qContrastTenTwentyPPriorGauss\%$ & $\qContrastTenTwentyBFGauss$ \\
         & $(\Delta q)_{\featThirtyFive,\featTwenty}$ & $\qContrastThirtyFiveTwentyMedGauss$ & $\qContrastThirtyFiveTwentyPGauss\%$ & $\qContrastThirtyFiveTwentyPPriorGauss\%$ & $\qContrastThirtyFiveTwentyBFGauss$ \\
         & $(\Delta q)_{\featThirtyFive,\featSixty}$ & $\qContrastThirtyFiveSixtyMedGauss$ & $\qContrastThirtyFiveSixtyPGauss\%$ & $\qContrastThirtyFiveSixtyPPriorGauss\%$ & $\qContrastThirtyFiveSixtyBFGauss$ \\
    \end{tabular}
    \end{ruledtabular}
\end{table}

\subsection{\texorpdfstring{Is each feature a local maximum?}{Is each feature a local maximum?}}
\label{sm: feature odds}

Here we test for the significance of each feature in the joint $p(m_1 \mid q)$. We use a pair of tests to assess the significance of two related, but different types of structure. First, we ask whether the feature is a local maximum: is the merger rate in a window around it higher than in two equally wide windows on either side (Table~\ref{tab: feature odds})? We also compare to the prior, computing the odds $\mathcal{O}_{\rm peak}$ by dividing the posterior odds by the prior odds, since the smooth Mat\'ern prior prefers monotonic densities over local peaks with an odds of roughly 1.5:1. 

We also compute significance of an excess over a local power law (Sec.~\ref{sm: significance}). This is a weaker test, which only tests for \textit{curvature} in the population density. Indeed, a steepening power law passes this test. Sec.~\ref{sm: peak odds} compares the $\featThirtyFive\,\Msun$ peak in $q \in [0.8, 1]$ with all mass ratios. Note that we chose these windows after seeing the inferred population, so neither test is a calibrated significance.

\begin{table}
    \renewcommand{\arraystretch}{1.3}
    \caption{Is each feature a localized peak? We compute $P_{\rm peak}$ as the posterior probability that the merger rate in the central window exceeds the rates in both side windows, integrating over the restricted region with $q\in [0.8, 1]$ for $\featTen$ and $\featThirtyFive\,\Msun$, $q\in [0.3, 0.65]$ for $\featTwenty$ and $\featSixty\,\Msun$. We compare against $P_{\rm peak}^{\rm prior}$, which is the prior probability for the same excess under the empirical-Bayes prior, using the odds ratio $\mathcal{O}_{\rm peak}$. We show the statistics of the \flexiblespins model, with the \gaussianspins odds in parentheses.}
    \label{tab: feature odds}
    \begin{ruledtabular}
    \begin{tabular}{lccccc}
        Feature & Central [\Msun] & Sides [\Msun] & $P_{\rm peak}$ & $P_{\rm peak}^{\rm prior}$ & $\mathcal{O}_{\rm peak}$ \\
        \hline
        $\featTen$ & $9$--$11$ & $5$--$7$, $13$--$15$ & $\peakOddsFeatTenPFlex\%$ & $\peakOddsFeatTenPPriorFlex\%$ & $\peakOddsFeatTenBFFlex$ ($\peakOddsFeatTenBFGauss$) \\
        $\featTwenty$ & $19$--$22$ & $13$--$16$, $25$--$28$ & $\peakOddsFeatTwentyPFlex\%$ & $\peakOddsFeatTwentyPPriorFlex\%$ & $\peakOddsFeatTwentyBFFlex$ ($\peakOddsFeatTwentyBFGauss$) \\
        $\featThirtyFive$ & $30$--$35$ & $20$--$25$, $40$--$45$ & $\peakOddsFeatThirtyFivePFlex\%$ & $\peakOddsFeatThirtyFivePPriorFlex\%$ & $\peakOddsFeatThirtyFiveBFFlex$ ($\peakOddsFeatThirtyFiveBFGauss$) \\
        $\featSixty$ & $55$--$65$ & $35$--$45$, $75$--$85$ & $\peakOddsFeatSixtyPFlex\%$ & $\peakOddsFeatSixtyPPriorFlex\%$ & $\peakOddsFeatSixtyBFFlex$ ($\peakOddsFeatSixtyBFGauss$) \\
    \end{tabular}
    \end{ruledtabular}
\end{table}

\subsection{The population at \texorpdfstring{$m_1\sim30\text{--}35\,\Msun$}{m1 ~ 30-35 Msun}}
\label{sm: peak odds}

The \ac{LVK} results in Refs.~\cite{LIGOScientific:2025pvj, LIGOScientific:2026ctl} (using \ac{GWTC-4} and \ac{GWTC-5}) suggested that the nature of the primary mass distribution is ambiguous at $m_1 \sim 30$--$35\,\Msun$. Either the distribution has a local maximum (a ``peak''), or it represents a change in the slope of the continuum (a ``break'', e.g., a steepening of the power law continuum of masses). In \ac{GWTC-5}, Ref.~\cite{LIGOScientific:2026ctl} actually found that a steepening was mildly favored over a local maximum.

While we observe this same ambiguity in the \textit{marginal} primary mass distribution, we emphasize that the mass spectrum for $q \in [0.8, 1]$ actually appears to prefer a \textit{peaked} $\featThirtyFive\,\Msun$ feature rather than the steepening of an already decreasing power law continuum: see Table~\ref{tab: peak odds}. We compare the merger rate in $m_1 \in [30, 35]\,\Msun$ with the rates in $[20, 25]$ and $[40, 45]\,\Msun$, asking if the merger rate rises into $m_1 \in [30, 35]\,\Msun$ then falls after, or if the merger rate is falling over all three windows. Table~\ref{tab: feature odds} applies the same test to all four features. For $q \in [0.8, 1]$, the distribution $p(m_1 \mid q>0.8)$ \textit{rises} into the $30$--$35\,\Msun$ window and falls after the window, with posterior-to-prior odds $\mathcal{O}_{\rm peak} = \peakOddsGapHiBFFlex$. Marginalized over all mass ratios, the odds for a localized peak are ambiguous, and mildly disfavoring a local peak, with $\mathcal{O}_{\rm peak} = \peakOddsGapAllBFFlex$ (Table~\ref{tab: peak odds}). The difference comes from the low-mass side of the feature: the $\featTwenty\,\Msun$ feature populates the region between $\featTen$ and $\featThirtyFive\,\Msun$ at unequal mass ratios, filling in the rise toward $\featThirtyFive\,\Msun$ in the marginal distribution. 

Either way, the $\featThirtyFive\,\Msun$ feature is a local \textit{excess} over the continuum. The chord test of Sec.~\ref{sm: significance} (which compares $\ln p$ with the power law joining the edges of the $[25, 40]\,\Msun$ window) triggers on both a peak or a steepening continuum. We find the excess is positive with posterior probability $\peakThirtyFiveExcessPLocFlex\%$ for $q \in [0.8, 1]$ ($\mathcal{O}_{\rm loc} = \peakThirtyFiveExcessOddsFlex$) and $\peakThirtyFiveExcessPLocAllQFlex\%$ over all mass ratios ($\mathcal{O}_{\rm loc} = \peakThirtyFiveExcessAllQOddsFlex$).

\begin{table}
    \renewcommand{\arraystretch}{1.3}
    \caption{Is the $\featThirtyFive\,\Msun$ peak a peak? We compute the odds of a rise-then-fall shape for the primary mass distribution integrated over all $q$, and the primary mass distribution restricted to $q \in [0.8, 1]$. $P_{\rm peak}$ is the posterior probability that the merger rate integrated over $m_1 \in [30, 35]\,\Msun$, $R[30\text{--}35]$, exceeds both $R[20\text{--}25]$ and $R[40\text{--}45]$, $P_{\rm peak}^{\rm prior}$ is the same quantity under the prior, and $\mathcal{O}_{\rm peak}$ is the implied odds ratio. The last two columns show posterior medians and 90\% intervals of ratios on merger rates in neighboring windows. Note the prior probability of $\sim \peakOddsGapAllPPriorFlex\%$ is smaller than the $1/3$ chance one would expect for an uncorrelated field; the Mat\'ern field prior favors monotonic behavior which \textit{a priori} disfavors a peak in the central window. The odds for a peak are much higher in the near-equal mass ratio window, indicating a peak is moderately disfavored in the \textit{marginal} primary mass distribution, but moderately significant for near-equal mass ratios.
}
    \label{tab: peak odds}
    \begin{ruledtabular}
    \begin{tabular}{llccccc}
        $q$ & Model & $P_{\rm peak}$ & $P_{\rm peak}^{\rm prior}$ & $\mathcal{O}_{\rm peak}$ & $\dfrac{R[{30\text{--}35}]}{R[{20\text{--}25}]}$ & $\dfrac{R[{30\text{--}35}]}{R[{40\text{--}45}]}$ \vspace{1mm} \\
        \hline
        all $q$ & \flexiblespins & $\peakOddsGapAllPFlex\%$ & $\peakOddsGapAllPPriorFlex\%$ & $\peakOddsGapAllBFFlex$ & $\peakOddsGapAllRatioLoFlex$ & $\peakOddsGapAllRatioHiFlex$ \\
         & \gaussianspins & $\peakOddsGapAllPGauss\%$ & $\peakOddsGapAllPPriorGauss\%$ & $\peakOddsGapAllBFGauss$ & $\peakOddsGapAllRatioLoGauss$ & $\peakOddsGapAllRatioHiGauss$ \\
        $[0.8, 1]$ & \flexiblespins & $\peakOddsGapHiPFlex\%$ & $\peakOddsGapHiPPriorFlex\%$ & $\peakOddsGapHiBFFlex$ & $\peakOddsGapHiRatioLoFlex$ & $\peakOddsGapHiRatioHiFlex$ \\
         & \gaussianspins & $\peakOddsGapHiPGauss\%$ & $\peakOddsGapHiPPriorGauss\%$ & $\peakOddsGapHiBFGauss$ & $\peakOddsGapHiRatioLoGauss$ & $\peakOddsGapHiRatioHiGauss$ \\
    \end{tabular}
    \end{ruledtabular}
\end{table}

\subsection{Events in each mass range}
\label{sm: reweight}

To count the events behind each feature, we use both reweighted event posterior samples~\cite{Galaudage:2019jdw, Moore:2021xhn}, and the raw \ac{PE} samples under the \ac{PE} prior~\cite{LIGOScientific:2018mvr, LIGOScientific:2020ibl, LIGOScientific:2021usb, KAGRA:2021vkt, LIGOScientific:2025slb, LIGOScientific:2026wfs}. We count events by their primary mass regions, in $m_1 \in [8, 12]$, $[15, 25]$, $[28, 40]$ and $[45, 75]\,\Msun$, around the $\featTen$, $\featTwenty$, $\featThirtyFive$ and $\featSixty\,\Msun$ features. Table~\ref{tab: reweight} gives, for each posterior sample, the expected number of events in each range, $\sum P$, and the number of events more likely to be inside the range than not, $N(P > 0.5)$, each---as usual---reporting the median and 90\% interval over posterior samples.

\begin{table}
    \caption{Number of events in each primary-mass range, integrated over all mass ratios: $\sum P$, the sum of the events' probabilities of lying in the range, and $N(P > 0.5)$, the number of events whose probability exceeds one half. Population-reweighted: median and 90\% interval over posterior samples. \ac{PE}: the same from the \ac{PE} posteriors (with the \ac{PE} prior), for comparison; these do not depend on the population and so carry no uncertainty.}
    \label{tab: reweight}
    \begin{ruledtabular}
    \begin{tabular}{lVccVccVcc}
        & & \multicolumn{2}{c}{\flexiblespins} & & \multicolumn{2}{c}{\gaussianspins} & & \multicolumn{2}{c}{\ac{PE}} \\
        $m_1$ range [$\Msun$] & & $\sum P$ & $N(P > 0.5)$ & & $\sum P$ & $N(P > 0.5)$ & & $\sum P$ & $N(P > 0.5)$ \\
        \hline
        $[8, 12]$ & & $\rwTenNRwFlex$ & $\rwTenNHalfRwFlex$ & & $\rwTenNRwGauss$ & $\rwTenNHalfRwGauss$ & & $\rwTenNPe$ & $\rwTenNHalfPe$ \\
        $[15, 25]$ & & $\rwTwentyNRwFlex$ & $\rwTwentyNHalfRwFlex$ & & $\rwTwentyNRwGauss$ & $\rwTwentyNHalfRwGauss$ & & $\rwTwentyNPe$ & $\rwTwentyNHalfPe$ \\
        $[28, 40]$ & & $\rwThirtyFiveNRwFlex$ & $\rwThirtyFiveNHalfRwFlex$ & & $\rwThirtyFiveNRwGauss$ & $\rwThirtyFiveNHalfRwGauss$ & & $\rwThirtyFiveNPe$ & $\rwThirtyFiveNHalfPe$ \\
        $[45, 75]$ & & $\rwSixtyNRwFlex$ & $\rwSixtyNHalfRwFlex$ & & $\rwSixtyNRwGauss$ & $\rwSixtyNHalfRwGauss$ & & $\rwSixtyNPe$ & $\rwSixtyNHalfPe$ \\
    \end{tabular}
    \end{ruledtabular}
\end{table}

\subsection{The upper end of the mass spectrum}
\label{sm: upper end}

\begin{figure}
    \centering
    \includegraphics[width=0.6\linewidth]{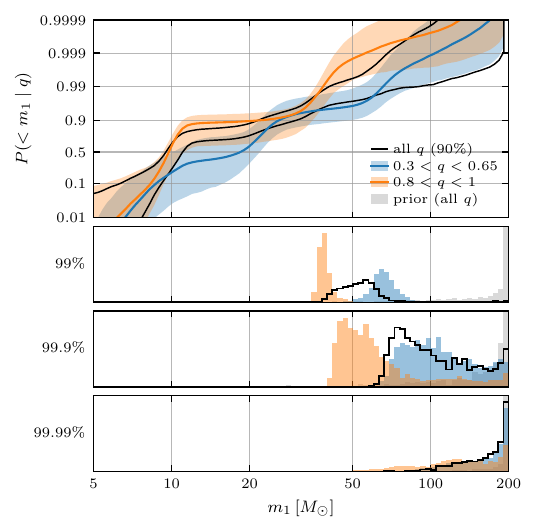}
    \caption{Top: the cumulative distribution of the primary mass over all mass ratios (black, 90\%) and restricted to $0.3 < q < 0.65$ (blue) and $0.8 < q < 1$ (orange; median and 90\%), for the \flexiblespins model. We scale the $y$-axis with the inverse sigmoid (logit) to aid readability. Below: the posteriors of the masses below which 99\%, 99.9\% and 99.99\% of mergers lie, in the same colors, and their empirical-Bayes prior over all mass ratios (gray; its pile-up at the upper edge of the $m_1$ grid is cut off).}
    \label{fig: m1 cdf}
\end{figure}

Figure~\ref{fig: m1 cdf} shows the cumulative distribution of $m_1$ over all mass ratios and in the two mass ratio ranges, and the posteriors of its upper percentiles. Near equal masses, the merger rate nearly vanishes above the $\featThirtyFive\,\Msun$ peak: for $q \in [0.8, 1]$, 99\% of mergers have $m_1 < \mOnePctNinetyNineHiFlex\,\Msun$ ($\mOnePctNinetyNineHiGauss\,\Msun$ for the \gaussianspins model), versus $\mOnePctNinetyNineLoFlex\,\Msun$ ($\mOnePctNinetyNineLoGauss\,\Msun$) for $q \in [0.3, 0.65]$ and $\mOnePctNinetyNineAllFlex\,\Msun$ ($\mOnePctNinetyNineAllGauss\,\Msun$) over all mass ratios. The 99.9th percentiles are qualitatively similar, $\mOnePctNinetyNineNineHiFlex$, $\mOnePctNinetyNineNineLoFlex$ and $\mOnePctNinetyNineNineAllFlex\,\Msun$, but are broader, and the 99.99th percentiles are essentially set by the prior \cite[e.g.,][]{Mould:2026sww}

\section{The spin distribution}
\label{sm: spins}

\subsection{Spins in each feature}
\label{sm: feature spins}

\begin{figure*}
    \centering
    \includegraphics[height=0.9\textheight]{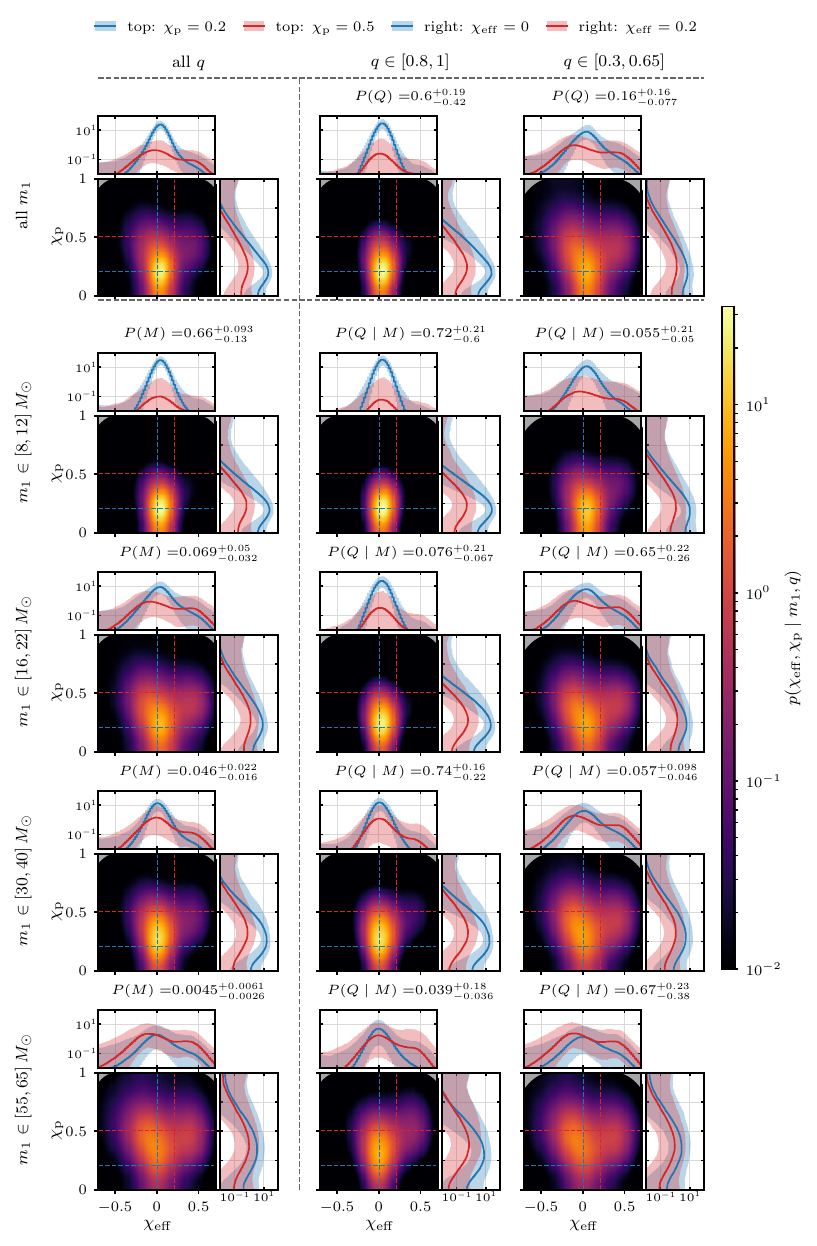}
    \caption{The joint spin distribution $p(\chieff, \chip \mid m_1, q)$ for the \flexiblespins model, in each primary mass region (rows: $m_1 \in [8, 12]$, $[16, 22]$, $[30, 40]$ and $[55, 65]\,\Msun$) %
    and mass ratio range (columns); the first row and column are over all $m_1$ and all $q$. Each block: the posterior median density (color), with slices at fixed $\chip$ (top) and fixed $\chieff$ (right), median and 90\%, on the color scale's logarithmic axis, marked on the heatmap by dashed lines. Above each block, the probability of its region: $P(M)$ of the primary-mass range $M$, $P(Q)$ of the mass ratio range $Q$, and $P(Q \mid M)$ (median and 90\%).}
    \label{fig: regions flexible}
\end{figure*}

\begin{figure*}
    \centering
    \includegraphics[height=0.9\textheight]{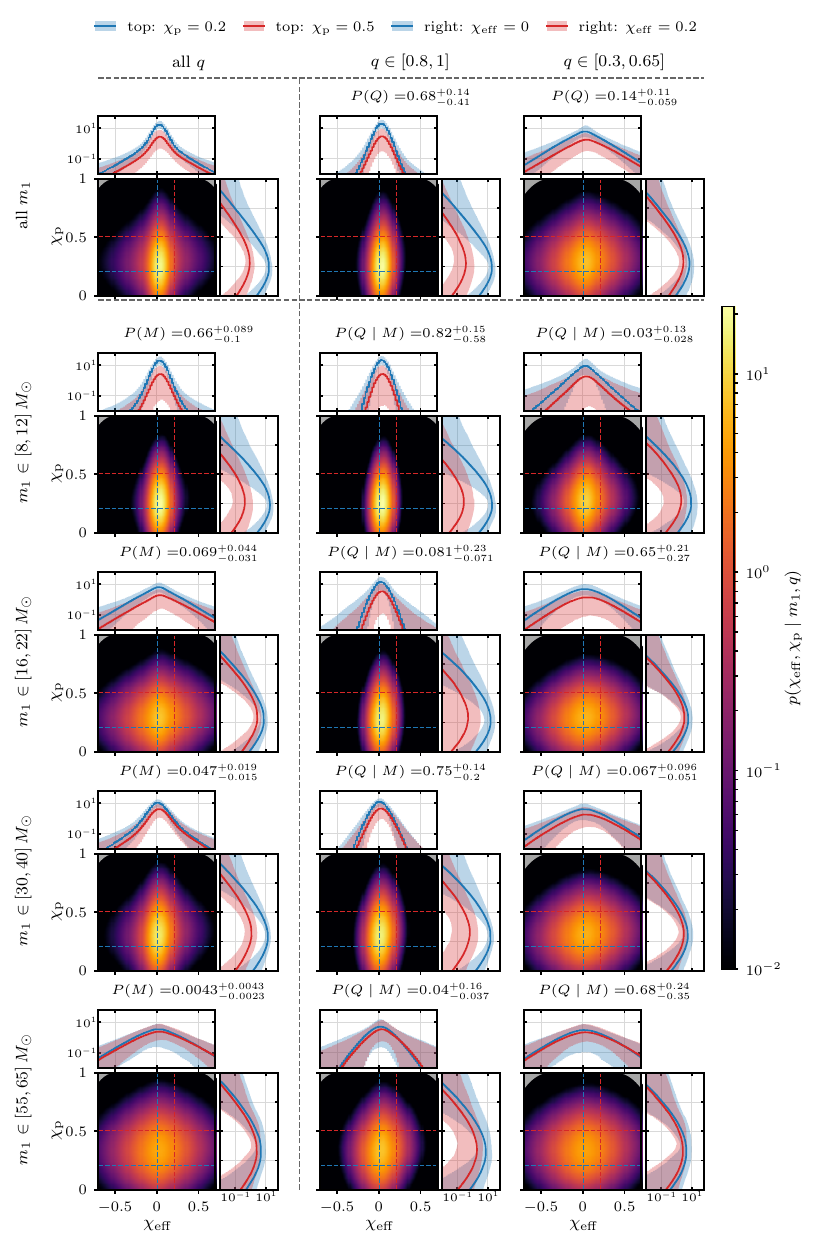}
    \caption{As Fig.~\ref{fig: regions flexible}, for the \gaussianspins model.}
    \label{fig: regions gaussian}
\end{figure*}

Figures~\ref{fig: regions flexible} and~\ref{fig: regions gaussian} show the joint $p(\chieff, \chip \mid m_1, q)$ in the feature regions and its one-dimensional slices, for both spin models. The near-equal-mass features have narrow $\chieff$ distributions concentrated at small $\chip$; the unequal-mass features have broad, symmetric $\chieff$ distributions and larger $\chip$.

For a second-generation primary of spin $\chi_f \approx 0.69$, isotropically oriented, and a slowly spinning first-generation secondary, $\chieff \approx \chi_f\cos\theta_1/(1 + q)$ and $\chip \approx \chi_f\sin\theta_1$. Isotropic tilts give, at $q = 0.5$,
\begin{equation}
    \mu_{\chieff} = 0, \quad \sigma_{\chieff} = \frac{\chi_f}{(1+q)\sqrt{3}} \approx 0.27, \quad \mu_{\chip} = \frac{\pi}{4}\chi_f \approx 0.54, \quad \sigma_{\chip} = \chi_f\sqrt{\frac{2}{3} - \frac{\pi^2}{16}} \approx 0.15,
\end{equation}
the expectation in Table~II of the main text. A small secondary spin of $0.1$--$0.2$ has negligible impact on $\chi_p$; it raises $\mu_{\chip}$ by $\approx 0.01$--$0.02$. Hierarchical mergers in \ac{AGN} disks would instead give preferentially aligned spins, and so positive $\chieff$ at low mass ratio~\cite{Li:2025iux}.

\subsection{Representative events}
\label{sm: events}

\begin{figure*}
    \centering
    \includegraphics[width=\linewidth]{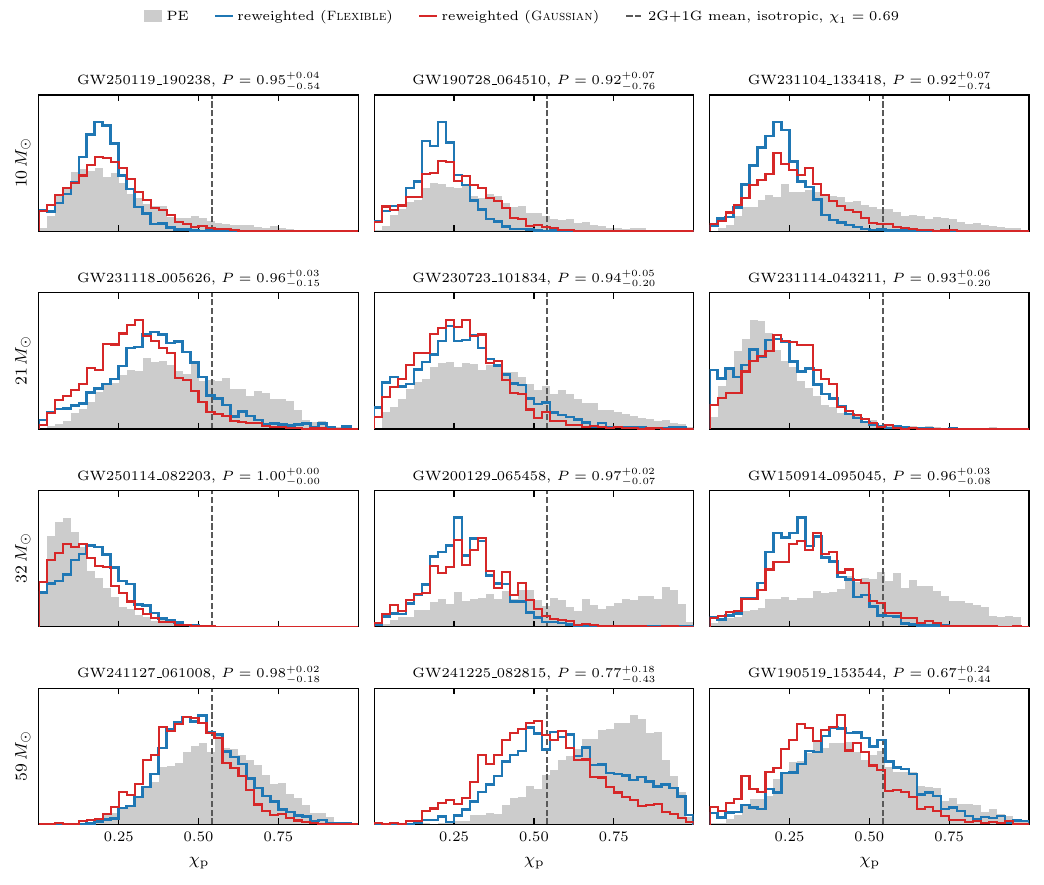}
    \caption{$\chip$ of the three most probable members of each feature's region, one row per feature. Each panel shows a different event's \ac{PE} posterior (gray), and the population-reweighted posteriors with the \flexiblespins (blue) and \gaussianspins (red) models. Dashed: the mean $\chip$ expected for a \twoGoneG binary, a second-generation primary with $\chi_f = 0.69$, isotropically oriented, and a nonspinning secondary, $\pi\chi_f/4 \approx 0.54$. Above each panel: the event's probability $P$ of lying in the region (median and 90\% over posterior samples, \flexiblespins).}
    \label{fig: chip events}
\end{figure*}

Figure~\ref{fig: chip events} shows the \ac{PE} and population-reweighted $\chip$ posteriors (Sec.~\ref{sm: reweight}) of the three most probable members of each feature's region of Fig.~2 of the main text, for both spin models. Few events measure $\chip$ well~\cite{Plunkett:2026aiq}, so most \ac{PE} posteriors are broad and reweighting moves them toward their feature's population: toward $\chip \approx 0.2$--$0.3$ in the $\featTen$, $\featTwenty$ and $\featThirtyFive\,\Msun$ features, and toward $\chip \approx 0.5$ (close to the mean expected of a \twoGoneG binary), in the $\featSixty\,\Msun$ feature. For instance, GW250114 (of the $\featThirtyFive\,\Msun$ feature \cite{LIGOScientific:2025rid}) measures a small $\chip$ on its own, while GW241225 prefers a large $\chip$, which the population pulls down toward $\approx 0.5$.

\subsection{The precessing spins of the \texorpdfstring{$\featTwenty\,\Msun$}{21 Msun} feature}
\label{sm: chip 20}

\begin{figure*}
    \centering
    \includegraphics[width=\linewidth]{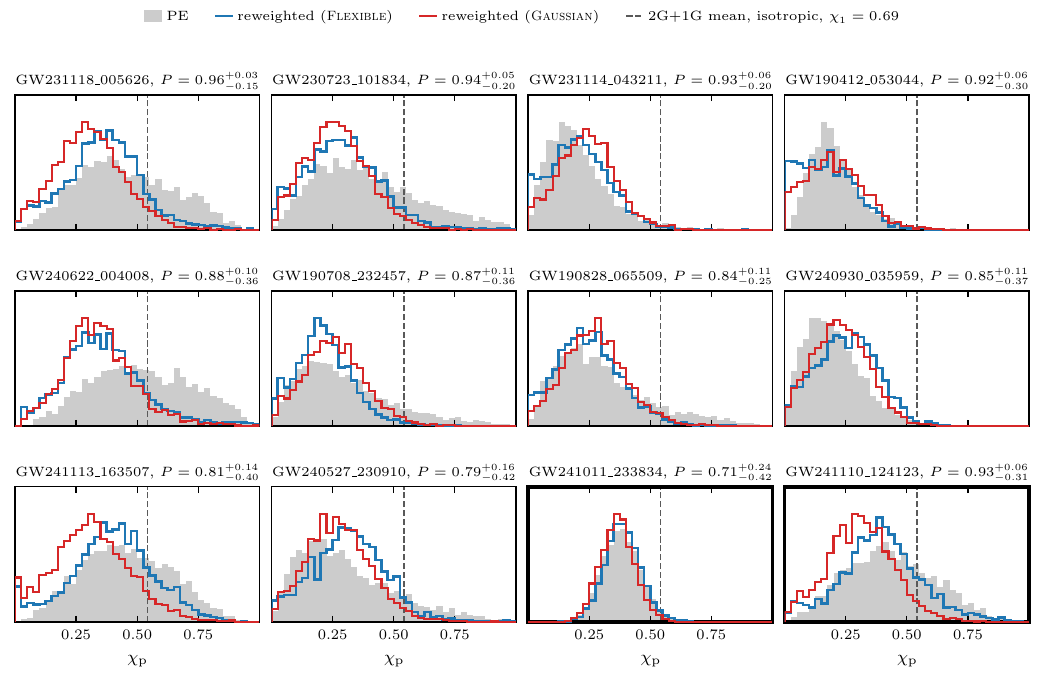}
    \caption{$\chip$ of the twelve events most likely to belong in the $\featTwenty\,\Msun$ feature's region ($m_1 \in [15, 25]\,\Msun$, $q \in [0.3, 0.65]$). The exceptional events GW241011 and GW241110 \cite{LIGOScientific:2025brd} are highlighted in darker frames. In each panel, the \ac{PE} posterior (gray), and the population-reweighted posteriors with the \flexiblespins (blue) and \gaussianspins (red) models. Dashed: the mean $\chip$ expected for a \twoGoneG binary, a second-generation primary with $\chi_f = 0.69$, isotropically oriented, and a nonspinning secondary, $\pi\chi_f/4 \approx 0.54$. Above each panel: the event's probability $P$ of lying in the region (median and 90\% over posterior samples, \flexiblespins).}
    \label{fig: chip members}
\end{figure*}

The $\featTwenty\,\Msun$ feature has $\mu_{\chip}$ below the $\approx 0.54$ expected of a second-generation primary (Table~II of the main text). To see qualitatively whether this is informed by the data or by the prior smoothness assumptions, Fig.~\ref{fig: chip members} shows the \ac{PE} and reweighted $\chip$ posteriors of the twelve events most probably in its region ($m_1 \in [15, 25]\,\Msun$, $q \in [0.3, 0.65]$), for both spin models. In general, we note that the \ac{PE} and reweighted posterior samples are typically smaller than the expected mean $\chip$ from \twoGoneG binaries. We also show the exceptional events GW241011 and GW241110 \cite{LIGOScientific:2025brd}.  

One may worry that prior smoothness of the spin field leads to ``interpolating'' the small $\chip$ between the $\featTen\,\Msun$ and $\featThirtyFive\,\Msun$ features. We do not suspect this is the case: under the empirical-Bayes prior, the difference in $\mu_{\chip}$ between the $\featTwenty\,\Msun$ feature and the $\featThirtyFive\,\Msun$ peak can exceed $\Delta\mu_{\chip} \gtrsim 0.25$ in magnitude, the rise a purely second-generation population would need, in $\sim\spinJumpPFlex\%$ of draws for the \flexiblespins model.
We emphasize this is a tentative result, and ultimately one should perform a set of injection-recovery tests to build a null distribution and assess the p-value empirically. This is outside the scope of this work.

\subsection{The \texorpdfstring{$\chieff$}{chi_eff} correlation with mass and mass ratio}
\label{sm: chieff corr}

The effective spin distribution has been found to correlate with several binary parameters: it broadens toward unequal masses~\cite{Callister:2021fpo, Adamcewicz:2022hce, Heinzel:2023hlb, LIGOScientific:2026ctl}, it broadens with redshift~\cite{Biscoveanu:2022qac, Heinzel:2023hlb}, and its width alternates narrow--broad--narrow--broad across the primary mass spectrum~\cite{Plunkett:2026pxt, Antonini:2025ilj, Tong:2025xir, Alvarez-Lopez:2026ymo}. Each of these correlations is usually measured with the spins conditioned on one binary parameter, with the rest of the population held fixed, and without assuming the mass, mass ratio or redshift are correlated. Here, we show that our model can reproduce the correlated structure in primary mass and mass ratio simultaneously.

\subsubsection{Mass ratio}

Averaged over primary mass, the width of the $\chieff$ distribution is $\sigma_{\chieff} = \chiQBroadSdQLoCoreFlex$ ($\chiQBroadSdQLoCoreGauss$) at $q = 0.35$, against $\chiQBroadSdQHiCoreFlex$ ($\chiQBroadSdQHiCoreGauss$) at $q = 0.85$, narrower near equal masses with probability $\chiQBroadProbCoreFlex\%$ ($\chiQBroadProbCoreGauss\%$), against $\chiQBroadProbPriorCoreFlex\%$ under the prior. This agrees with the linear and spline $\chieff \mid q$ models of \citet{LIGOScientific:2026ctl} (Sec.~\ref{sm: lvk}), and our models find it without assuming a functional form in $q$. In our population, the broadening comes from the two families of features: the narrow spin distributions of the $\featTen$ and $\featThirtyFive\,\Msun$ peaks at $q \sim 1$ and the broad ones of the $\featTwenty$ and $\featSixty\,\Msun$ features at $q \sim 0.5$; Ref.~\cite{Vijaykumar:2026zjy} argues explicitly that this kind of separation along hierarchical lines can explain the observed broadening (cf. also Refs.~\cite{Callister:2021fpo, KAGRA:2021duu, Adamcewicz:2022hce, Heinzel:2023hlb, LIGOScientific:2025pvj, LIGOScientific:2026ctl}).

\subsubsection{Primary mass}

\begin{figure*}
    \centering
    \includegraphics[width=\linewidth]{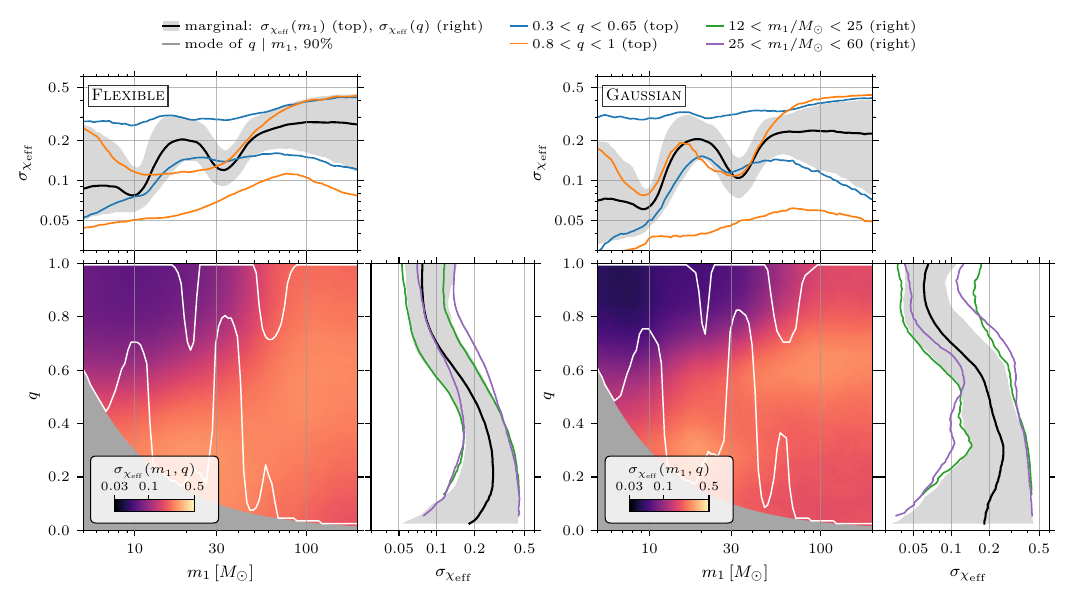}
    \caption{The width of the effective-spin distribution across the mass plane, for the \flexiblespins (left) and \gaussianspins (right) models. Central panels: the median inferred $\sigma_{\chieff}(m_1, q)$, the standard deviation of $p(\chieff \mid m_1, q)$, with the 90\% interval of the mode of $q$ at each $m_1$ (white curves, as in Fig.~1 of the main text); the gray region is excluded by $m_2 > 3\,\Msun$. Top panels: the marginal width $\sigma_{\chieff}(m_1)$, averaged over $p(q \mid m_1)$ (black and gray: median and 90\%), and conditional on $q \in [0.3, 0.65]$ and $[0.8, 1]$ (blue, orange; 90\%, as in Fig.~1 of the main text). Right panels: the marginal width $\sigma_{\chieff}(q)$, averaged over $p(m_1 \mid q)$, and conditional on $12 < m_1/\Msun < 25$ and $25 < m_1/\Msun < 60$ (green, purple; 90\%). All widths are computed for $|\chieff| < 0.8$, to excise unphysical regions of the spin plane, where the uncertainty in the population density can unphysically inflate the measured population widths. At fixed $m_1$, the width is narrow near $q = 1$ and broad at low $q$; since the typical mass ratio oscillates with $m_1$, the marginal $\sigma_{\chieff}(m_1)$ alternates narrow--broad--narrow--broad, small at the $\featTen$ and $\featThirtyFive\,\Msun$ peaks and large at $\sim 18$--$20$ and $\gtrsim 45\,\Msun$.
    }
    \label{fig: chi_eff width}
\end{figure*}

Our models also recover the narrow--broad--narrow--broad structure in primary mass (Fig.~\ref{fig: chi_eff width}), as observed in Refs~\cite[e.g.,][]{Tong:2025xir, Flanagan:2026ayy, Plunkett:2026pxt}. The $\chieff$ distribution is narrow and preferentially positive for $m_1\sim\featTen\,\Msun$ and narrow and symmetric for $m_1\sim\featThirtyFive \,\Msun$. For $m_1\sim\featTwenty\,\Msun$ and $m_1\gtrsim 45\,\Msun$, the distribution of $\chieff$ is symmetric and broad. 

This structure appears in the width of the $\chieff$ distribution after \textit{marginalizing} over all mass ratios (black curves in Fig.~\ref{fig: chi_eff width}). The width of the effective spin distribution, however, does not evolve \textit{explicitly} through primary mass, but rather via mass ratio. The mass ratio distribution varies with primary mass, from $q \sim 1$ at the $\featTen$ and $\featThirtyFive\,\Msun$ peaks to $q \sim 0.5$ at the $\featTwenty$ and $\featSixty\,\Msun$ features (Fig.~1 of the main text), while within a fixed band of mass ratio the width changes slowly with primary mass; the oscillation appears only when the bands are combined. At fixed primary mass, the data show an explicit dependence on mass ratio: for $12 \lesssim m_1 \lesssim 40\,\Msun$, the width at $q \in [0.3, 0.65]$ is $\sim 2.5$--$3$ times that at $q \in [0.8, 1]$, with probability $97$--$99.8\%$ in both models (right panels of Fig.~\ref{fig: chi_eff width}). A width that depends only on mass ratio therefore explains both correlations. The one exception to a slowly varying width at fixed $q$ is near equal masses above $\sim 50\,\Msun$, where the width rises in all our models; this may be a genuine dependence on primary mass, or near-equal-mass mergers of two second-generation black holes.

\subsection{Mass ratio dependence and comparison with \ac{GWTC-5}}
\label{sm: lvk}

\begin{figure}
    \centering
    \includegraphics[width=\linewidth]{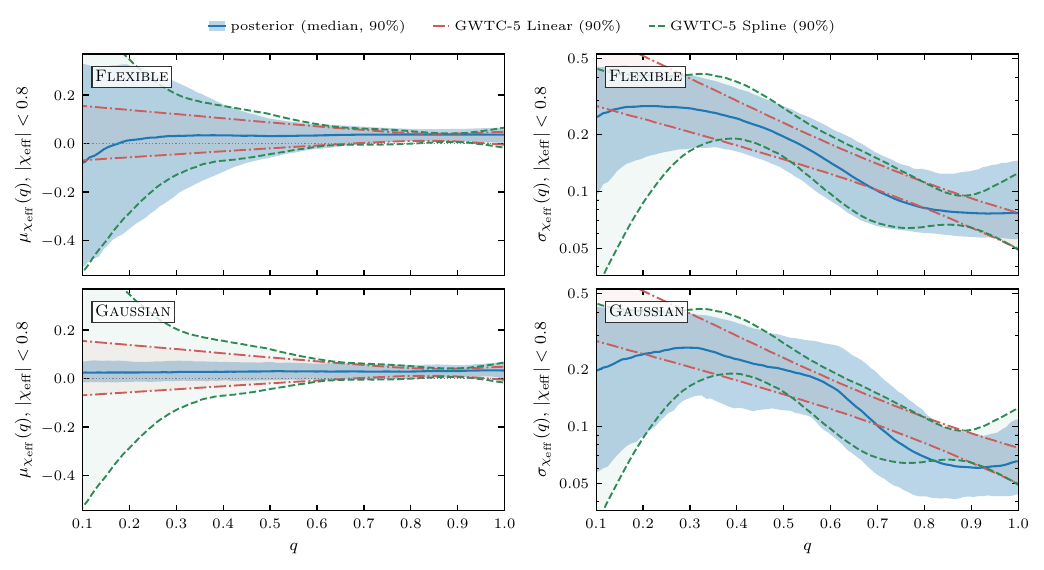}
    \caption{The mean (left) and width (right) of $\chieff$ against mass ratio, averaged over primary mass, for both spin models (median and 90\%), with the 90\% bounds of the \ac{GWTC-5} linear and spline $p(\chieff \mid q)$ models~\cite{Callister:2021fpo,Heinzel:2023hlb,LIGOScientific:2026ctl}.}
    \label{fig: mean width q}
\end{figure}

Figure~\ref{fig: mean width q} shows the mean and width of $\chieff$ against mass ratio, averaged over primary mass, with the linear and spline $p(\chieff \mid q)$ models of \citet{LIGOScientific:2026ctl}, whose Gaussian widths we take from their public \textsc{popsummary} files. Those widths are not restricted to $|\chieff| < 0.8$, so the comparison is approximate where the tails matter. Our width is consistent with both models where the events constrain it, and the mean of $\chieff$ is nearly independent of $q$ while its width grows, which favors isotropic orientations at low $q$. The dependence of $\chip$ on mass ratio is less robust: in the \flexiblespins model the mean and width of $\chip$ both decrease toward $q = 1$, while in the \gaussianspins model both are nearly independent of $q$, so we do not claim a mass ratio dependence of $\chip$.

\section{Sampling and Monte Carlo uncertainty}
\label{sm: mc}

\subsection{Sampling and convergence}
\label{sm: sampling}

The models are written in \textsc{JAX} and \textsc{NumPyro}~\cite{Phan:2019numpyro} and run on a single GPU. We sample all latent variables jointly with the No-U-Turn Sampler~\cite{Hoffman:2014nuts} (target acceptance 0.7, maximum tree depth 7), and using a block-dense mass matrix for the kernel hyperparameters (which are typically correlated \textit{a-posteriori}, \cite[e.g.,][]{}), and with a diagonal mass matrix for the white-noise coefficients. Each model runs two chains from independent random draws of the prior, each with 4000 warm-up steps and 5000 steps thinned to 1000 samples. Table~\ref{tab: convergence} lists the rank-normalized split $\hat{R}$ and the bulk effective sample size~\cite{Vehtari:2021rhat}, computed with \textsc{ArviZ}~\cite{Kumar:2019arviz}, for a few representative hyperparameters and reported quantities. All have $\hat{R} \leq 1.003$ and effective sample sizes above 500 out of 2000 samples; the smallest is for the location of the $\featTen\,\Msun$ peak, $\approx 500$--$600$.

\begin{table}
    \caption{Convergence and Monte Carlo systematics for both spin models: rank-normalized split $\hat{R}$ \cite{Vehtari:2021rhat}, bulk effective sample size~\cite{Vehtari:2021rhat} out of 2000 posterior samples, and Monte Carlo systematics $\sigma_{\rm syst}/\sigma_{\rm stat}$ (see Sec.~\ref{sm: mc syst}) \cite{Heinzel:2025ogf}. We show representative hyperparameters for the redshift index $\lambda$, and the amplitude, smoothness and ranges kernel parameters inferred for the mass field. We also show convergence statistics on a few reported quantities: the locations $\mu$ of the four peaks (from the joint fits of Table~I of the main text) and the $m_1$-averaged width of $\chieff$ at $q = 0.35$ and $0.85$.}
    \label{tab: convergence}
    \begin{ruledtabular}
    \begin{tabular}{lVcccVccc}
        & & \multicolumn{3}{c}{\flexiblespins} & & \multicolumn{3}{c}{\gaussianspins} \\
        Quantity & & $\hat{R}$ & ESS & $\sigma_{\rm syst}/\sigma_{\rm stat}$ & & $\hat{R}$ & ESS & $\sigma_{\rm syst}/\sigma_{\rm stat}$ \\
        \hline
        $\lambda$ & & $\convLambRhatFlex$ & $\convLambEssFlex$ & & & $\convLambRhatGauss$ & $\convLambEssGauss$ & \\
        $\ln s_{\rm mass}$ & & $\convAmpRhatFlex$ & $\convAmpEssFlex$ & & & $\convAmpRhatGauss$ & $\convAmpEssGauss$ & \\
        $\ln \nu_{\rm mass}$ & & $\convNuRhatFlex$ & $\convNuEssFlex$ & & & $\convNuRhatGauss$ & $\convNuEssGauss$ & \\
        $\ln \ell_{\rm mass}$ & & $\convRangeRhatFlex$ & $\convRangeEssFlex$ & & & $\convRangeRhatGauss$ & $\convRangeEssGauss$ & \\
        $\ln \mathcal{L}$ & & $\convLnLRhatFlex$ & $\convLnLEssFlex$ & & & $\convLnLRhatGauss$ & $\convLnLEssGauss$ & \\
        $\mu_{\featTen}$ & & $\convPeakTenRhatFlex$ & $\convPeakTenEssFlex$ & $\convPeakTenSystFlex$ & & $\convPeakTenRhatGauss$ & $\convPeakTenEssGauss$ & $\convPeakTenSystGauss$ \\
        $\mu_{\featTwenty}$ & & $\convPeakTwentyRhatFlex$ & $\convPeakTwentyEssFlex$ & $\convPeakTwentySystFlex$ & & $\convPeakTwentyRhatGauss$ & $\convPeakTwentyEssGauss$ & $\convPeakTwentySystGauss$ \\
        $\mu_{\featThirtyFive}$ & & $\convPeakThirtyFiveRhatFlex$ & $\convPeakThirtyFiveEssFlex$ & $\convPeakThirtyFiveSystFlex$ & & $\convPeakThirtyFiveRhatGauss$ & $\convPeakThirtyFiveEssGauss$ & $\convPeakThirtyFiveSystGauss$ \\
        $\mu_{\featSixty}$ & & $\convPeakSixtyRhatFlex$ & $\convPeakSixtyEssFlex$ & $\convPeakSixtySystFlex$ & & $\convPeakSixtyRhatGauss$ & $\convPeakSixtyEssGauss$ & $\convPeakSixtySystGauss$ \\
        $\sigma_{\chieff}(q = 0.35)$ & & $\convSdQLoRhatFlex$ & $\convSdQLoEssFlex$ & $\convSdQLoSystFlex$ & & $\convSdQLoRhatGauss$ & $\convSdQLoEssGauss$ & $\convSdQLoSystGauss$ \\
        $\sigma_{\chieff}(q = 0.85)$ & & $\convSdQHiRhatFlex$ & $\convSdQHiEssFlex$ & $\convSdQHiSystFlex$ & & $\convSdQHiRhatGauss$ & $\convSdQHiEssGauss$ & $\convSdQHiSystGauss$ \\
    \end{tabular}
    \end{ruledtabular}
\end{table}

\subsection{Monte Carlo systematics}
\label{sm: mc syst}

\begin{figure*}
    \centering
    \includegraphics[width=\linewidth]{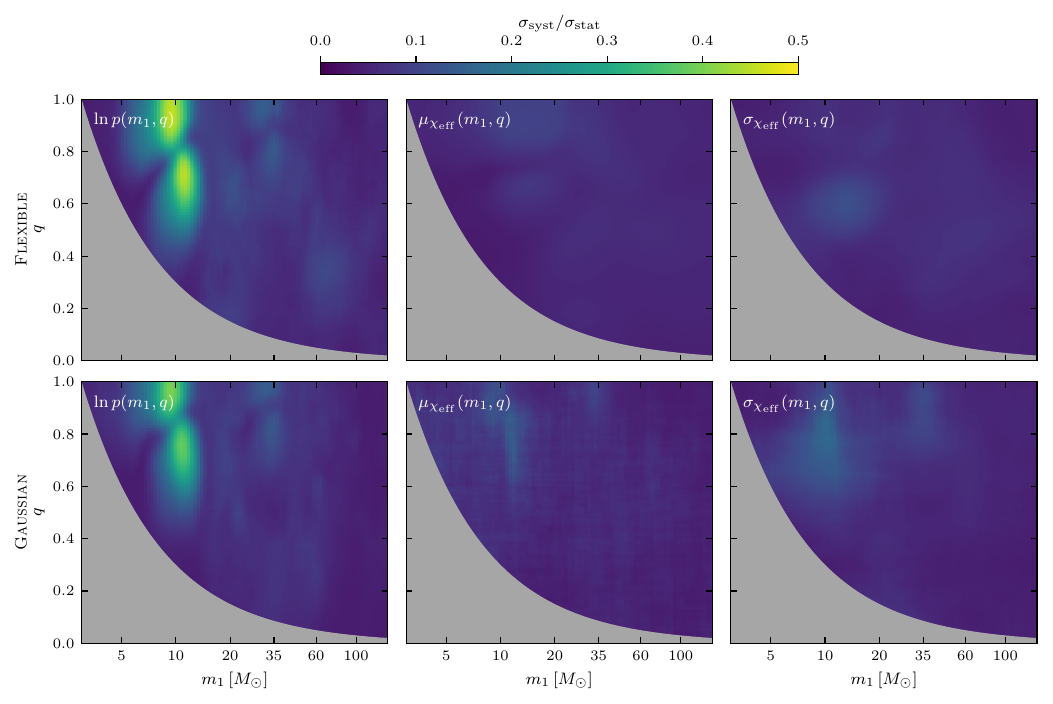}
    \caption{Monte Carlo systematics across the mass plane: $\sigma_{\rm syst}/\sigma_{\rm stat}$ of $\ln p(m_1, q)$ (left), and of the mean (middle) and standard deviation (right) of $\chieff$ in each $(m_1, q)$ bin, for the \flexiblespins (top) and \gaussianspins (bottom) models. Gray: excluded by $m_2 > 3\,\Msun$.}
    \label{fig: mc maps}
\end{figure*}

\begin{figure*}
    \centering
    \includegraphics[width=\linewidth]{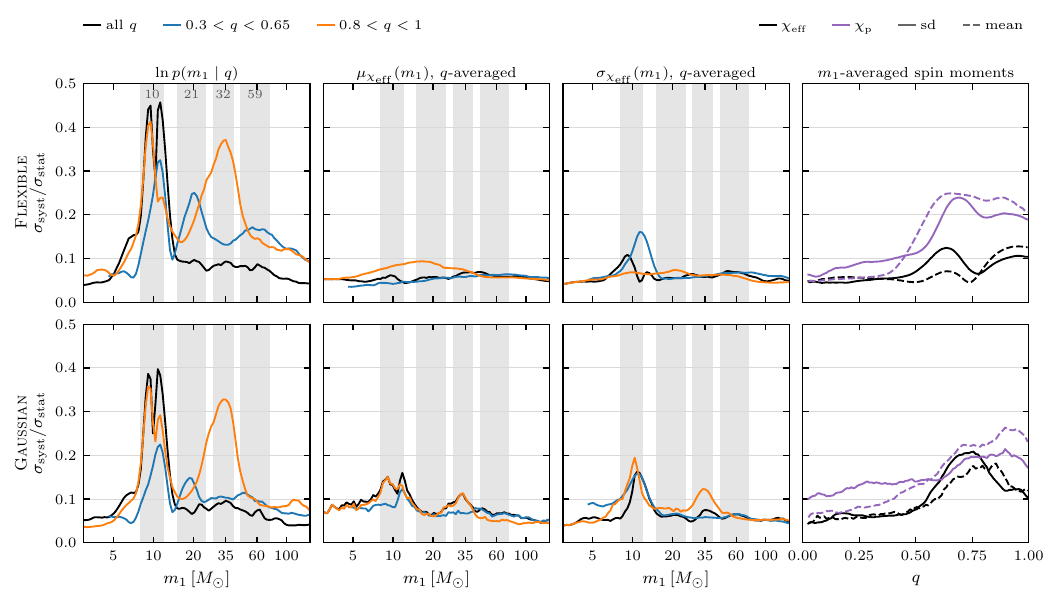}
    \caption{Monte Carlo systematics of the one-dimensional quantities: $\sigma_{\rm syst}/\sigma_{\rm stat}$ of $\ln p(m_1 \mid q \in \textrm{range})$ (first column), and of the $q$-averaged mean (second) and standard deviation (third) of $\chieff$ against $m_1$, for all $q$ (black) and the two mass ratio ranges (colors), and of the $m_1$-averaged means (dashed) and standard deviations (solid) of $\chieff$ (black) and $\chip$ (purple) against $q$ (last column). Gray: the $m_1$ windows of the four features, labeled in the first panel.}
    \label{fig: mc curves}
\end{figure*}

The Monte Carlo estimates of $\hat{\mathcal{L}}_i$ and $\hat{\xi}$ make the likelihood itself uncertain. Following \citet{Heinzel:2025ogf}, we estimate for each reported quantity the spread $\sigma_{\rm syst}$ of its posterior mean over Monte Carlo realizations of the \ac{PE} samples and injections, from the same importance weights that enter the likelihood, and compare it with the posterior standard deviation $\sigma_{\rm stat}$. A quantity is robust to the Monte Carlo error if $\sigma_{\rm syst} \ll \sigma_{\rm stat}$. Across the mass plane (Fig.~\ref{fig: mc maps}) and for the one-dimensional quantities of the main text (Fig.~\ref{fig: mc curves}), $\sigma_{\rm syst}/\sigma_{\rm stat}$ is below $\mcMaxMapFlex$ ($\mcMaxMapGauss$) for the \flexiblespins (\gaussianspins) model, and below $\sim 0.2$ for every spin moment except the $m_1$-averaged $\chip$ moments at $q \gtrsim 0.6$. The largest values are in the merger rate at the $\featTen\,\Msun$ peak and in $p(m_1 \mid q \in [0.8, 1])$ at the $\featThirtyFive\,\Msun$ peak, where the rate is best measured and so $\sigma_{\rm stat}$ is smallest. The total information lost to Monte Carlo uncertainty~\cite{Heinzel:2025ogf} is $\mcPrecisionFlex$ ($\mcPrecisionGauss$) bits.

\subsection{Effective sample sizes and variance thresholds}
\label{sm: cuts}

Flexible models can place structure on scales finer than an event's \ac{PE} samples resolve. There, $\hat{\mathcal{L}}_i$ rests on a few samples, and the sampler can be rewarded for fitting Monte Carlo noise: a narrow excess placed on a few samples of one event raises $\ln\hat{\mathcal{L}}$ by chance. We therefore require $N_{{\rm eff}, i} \geq 100$ for every event, imposed as a smooth penalty that keeps the log density differentiable (following \cite[e.g.,][]{Callister:2023tgi,Heinzel:2024hva,Heinzel:2024jlc}). Our results do not depend on the threshold. With $N_{{\rm eff}, i} \geq 50$ and $\geq 30$, the $m_1$-averaged width of $\chieff$ is $\cutNeffFiftySdQLoFlex$ and $\cutNeffThirtySdQLoFlex$ at $q = 0.35$ and $\cutNeffFiftySdQHiFlex$ and $\cutNeffThirtySdQHiFlex$ at $q = 0.85$ (\flexiblespins), against $\cutBaseSdQLoFlex$ and $\cutBaseSdQHiFlex$ with our threshold of 100; for the \gaussianspins model with $N_{{\rm eff}, i} \geq 50$, $\cutNeffFiftySdQLoGauss$ and $\cutNeffFiftySdQHiGauss$ against $\cutBaseSdQLoGauss$ and $\cutBaseSdQHiGauss$. With the lower thresholds the posterior moves to a huge variance, $\sigma^2_{\ln\mathcal{L}} = \cutNeffThirtyVarFlex$ for a looser $N_{{\rm eff}, i} \geq 30$ against $\cutBaseVarFlex$, the signature of the sampler stuck fitting Monte Carlo noise, which is why we stick to 100. %

A common alternative to $N_{\rm eff}$ thresholds is a threshold on the variance of the log-likelihood estimate, typically $\sigma^2_{\ln\mathcal{L}} < 1$~\cite{Essick:2022ojx, Talbot:2023pex}. For a model of this flexibility, it is actually much stricter than necessary~\cite{Essick:2022ojx, Heinzel:2025ogf} and artificially limits the space of models that can be explored; an additional systematic which is often not quantified (and which we do not quantify here). Ultimately, what matters for any reported quantity is not the variance of $\ln\hat{\mathcal{L}}$ but how much systematic error the Monte Carlo estimates contribute ($\sigma_{\rm syst}/\sigma_{\rm stat}$), which we compute using \textsc{population-error} \cite{Heinzel:2025ogf}, and which is below $\lesssim 0.5$ for every quantity we report (Sec.~\ref{sm: mc syst}).

We do explore alternative variance thresholds, we reran both models with thresholds $\sigma^2_{\ln\mathcal{L}} < 4$ and $< 1$, again imposed as smooth penalties. Our baseline runs have $\sigma^2_{\ln\mathcal{L}} = \cutBaseVarFlex$ ($\cutBaseVarGauss$) for the \flexiblespins (\gaussianspins) model, and the threshold at 4 changes nothing we report. The threshold at 1 lowers the log-likelihood from $\cutBaseLnLFlex$ to $\cutVarOneLnLFlex$, excluding the region of the parameter space that the data prefer, and smooths every feature as the sampler is confined to the smoothest regions. For instance, the width of $\chieff$ at $q = 0.85$ is $\cutBaseSdQHiFlex$ in the baseline, $N_{{\rm eff}, i} \geq 100$ runs, compared to $\cutVarOneSdQHiFlex$ in the variance $\sigma^2_{\ln \mathcal{L}}$ run. At $q = 0.35$, the baseline run measures $\cutBaseSdQLoFlex$ as compares to the $\sigma^2_{\ln \mathcal{L}}$ run with $\cutVarOneSdQLoFlex$ (\flexiblespins model). Even so, the width is narrower near equal masses with probability $\cutVarOneProbFlex\%$ ($\cutVarOneProbGauss\%$ in \gaussianspins model), so many of our conclusions hold with the strictest thresholds too.

\begin{figure*}
    \centering
    \includegraphics[width=\linewidth]{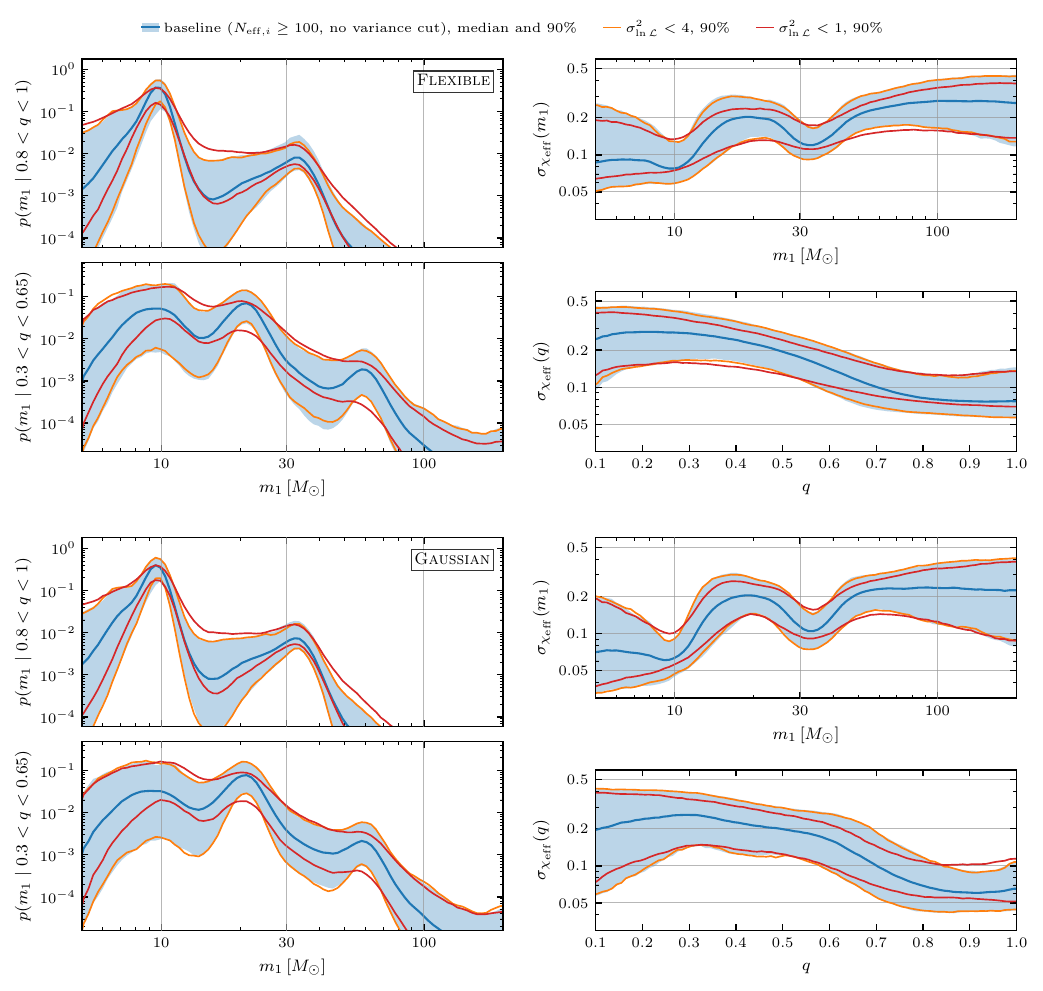}
    \caption{The baseline inference ($N_{{\rm eff}, i} \geq 100$ cut; median and 90\%) against cuts on the variance of the log-likelihood estimate, $\sigma^2_{\ln\mathcal{L}} < 4$ and $< 1$ (90\%), for the \flexiblespins (top block) and \gaussianspins (bottom block) models. Left: the primary mass distribution at $0.8 < q < 1$ (upper) and $0.3 < q < 0.65$ (lower). Right: the width of $\chieff$ averaged over mass ratio, against $m_1$ (upper), and averaged over primary mass, against $q$ (lower), for $|\chieff| < 0.8$.}
    \label{fig: cuts}
\end{figure*}

\ifdefined\combinedpdf\else  %
\bibliography{main}
\fi

\ifdefined\combinedpdf\expandafter \fi
}{}

\end{document}